\pdfoutput=1

\documentclass[a4paper,11pt]{article}
\usepackage{jheppub}
\makeatletter\gdef\@fpheader{\relax}\makeatother  %
\usepackage[T1]{fontenc}
\usepackage{lmodern}
\usepackage{amsmath,amssymb}
\usepackage{booktabs}
\usepackage{mdframed}  %
\newenvironment{problembox}[1]{\begin{mdframed}[frametitle={#1},frametitlealignment=\centering,backgroundcolor=blue!6,leftmargin=0cm,rightmargin=0cm,topline=false,bottomline=false,leftline=false,rightline=false,nobreak=true,skipabove=\medskipamount,skipbelow=\medskipamount,innerbottommargin=8pt]\vspace{-0.1cm}}{\end{mdframed}}
\usepackage{graphicx}
\usepackage{tikz}
\usetikzlibrary{arrows.meta,positioning,calc,decorations.pathreplacing}

\newcommand{\opt}[1]{\texttt{-{}-#1}}

\title{\texttt{scone}: a cone solver for the S-matrix bootstrap}
\author{Andrea Guerrieri}
\affiliation{Department of Mathematics, City St.~George's, University of London,\\ Northampton Square, EC1V 0HB, London, UK}
\emailAdd{andrea.leonardo.guerrieri@gmail.com}

\abstract{%
The non-perturbative S-matrix bootstrap carves out the space of scattering amplitudes compatible with causality, crossing and unitarity.
In practice, this program can be translated into a convex optimization problem with two difficulties: its constraints come in many forms, and the ansatz for the amplitude is so ill-conditioned that hundreds of digits are needed to solve it.
We present \texttt{scone}, a cone solver designed around both.
Each constraint is stated in its natural form, and one change of variables, computed once in high precision, removes the ill-conditioning, so that the iterations run in double-double arithmetic.
Every answer comes with a certificate, checked in high precision, that nothing compatible with the constraints does better, to the accuracy asked.
On five families of problems, from one massive scalar to ten-dimensional supergravity, \texttt{scone} is typically 10 to 26 times faster than SDPB, the standard solver of the field.
A pion problem that took 6\,h\,40\,min in 2020 now takes one minute.
}

\begin{document}
\setcounter{tocdepth}{1}  %
\maketitle
\flushbottom

\section{Introduction and main results}\label{sec:introduction}

Particles cannot interact arbitrarily strongly.
Analyticity, crossing symmetry and unitarity of the scattering amplitude bound their couplings.
The non-perturbative S-matrix bootstrap computes such bounds~\cite{Paulos:2016but, Paulos:2017fhb, Homrich:2019cbt}, from pion scattering~\cite{Guerrieri:2018uew,Guerrieri:2020bto} to the first correction to supergravity~\cite{Guerrieri:2021ivu,Guerrieri:2022sod}.
By now it has been applied to theories in two dimensions~\cite{Paulos:2016but,Cordova:2018uop,He:2018uxa,Homrich:2019cbt,Cordova:2019lot,Bercini:2019vme,Karateev:2019ymz,Kruczenski:2020ujw,Tourkine:2021fqh,Chen:2021pgx,Correia:2022dyp,Cordova:2023wjp,Copetti:2024dcz,Cordova:2025bah}, to confining flux tubes~\cite{EliasMiro:2019kyf,EliasMiro:2021nul,Gaikwad:2023hof,Guerrieri:2024ckc} and to many systems in higher dimensions~\cite{Hebbar:2020ukp,Bose:2020shm,Bose:2020cod,Karateev:2022jdb,Chen:2022nym,EliasMiro:2022xaa,Haring:2022sdp,Acanfora:2023axz,Bhat:2023puy,Haring:2023zwu,Alday:2025pmg,He:2023lyy,He:2024nwd,Guerrieri:2024jkn,He:2025gws,Correia:2025uvc,Gumus:2025hwq,EliasMiro:2026utl,Ferretti:2026iij,Bocchia:2026lty,Evans:2026ome,Cordoba:2026wsy}, and it has dual, dispersive and neural formulations~\cite{Guerrieri:2020kcs,Correia:2020xtr,He:2021eqn,Guerrieri:2021tak,Tourkine:2023xtu,Gumus:2024lmj,deRham:2025vaq,Gumus:2026mhb}.
Above two dimensions the standard method writes the generic $2\to 2$ amplitude as a truncated series in conformal variables $\rho(s)$, $\rho(t)$, $\rho(u)$ of the Mandelstam invariants, the \emph{$\rho$-series ansatz}~\cite{Paulos:2017fhb}, which reads schematically
\begin{equation}
    T(s,t,u)=\sum_{a+b+c\leq N}\alpha_{abc}\,\rho(s)^a\rho(t)^b\rho(u)^c.
\label{eq:rho-ansatz}
\end{equation}
Its coefficients $\alpha_{abc}$ can be optimized with a general-purpose solver; the common choice is the arbitrary-precision solver SDPB~\cite{Simmons-Duffin:2015qma,Landry:2019qug}, run at a precision of order 200 to 300 digits~\cite{Paulos:2017fhb,Haring:2022sdp,Ferretti:2026iij}.

Such computations are expensive.
In 2020 one such optimization for massless pions took 6\,h\,40\,min on 40 cores, at 1000 bits~\cite{Guerrieri:2020bto}.
On the same number of cores SDPB now solves it in 20\,min.
Our solver, \texttt{scone}, with default options and asked for the same accuracy, reaches and certifies the same optimum in 1\,min\,4\,s: the cost is not intrinsic to the problem.

To fix ideas, take one massive scalar in $3+1$ dimensions, with the improved version of the ansatz \eqref{eq:rho-ansatz} used in~\cite{EliasMiro:2026utl}, truncated at $N=8$.
The optimization problem reads
\begin{equation}\label{eq:instance}
\begin{aligned}
\text{maximize}\quad & b\cdot \alpha\quad\text{over } \alpha\in\mathbb{R}^{131}\,,\\
\text{subject to}\quad & |1+i\,f_j\cdot \alpha|\le1\,, && j=1,\dots,3173\,,\\
 & p_i\cdot \alpha\ge0\,, && i=1,\dots,2398\,.
\end{aligned}
\end{equation}
Here the vector $\alpha$ contains the coefficients of the ansatz, and $b$, $p_i$ (real) and $f_j$ (complex) are known vectors.
Each $1+i\,f_j\cdot \alpha$ is a partial wave at one sampled energy, which unitarity confines to the unit disc: we call such a constraint a \emph{disc}.
The $p_i\cdot \alpha\ge0$ are positivity conditions on the amplitude.
The objective is $b\cdot \alpha=-c_0=-\tfrac{1}{32\pi}T(\tfrac{4}{3}m^2,\tfrac{4}{3}m^2,\tfrac{4}{3}m^2)$: we seek the minimum of $c_0$, the value of the amplitude at the crossing symmetric point.

At first sight nothing in~\eqref{eq:instance} looks costly.
The cost is hidden in the sums $f_j\cdot \alpha$, whose terms nearly cancel, because the basis functions of the ansatz are nearly linearly dependent~\cite{Paulos:2017fhb}: in every disc of this example, at the optimum, the largest single term exceeds the whole sum by a factor between $10^{31}$ and $10^{39}$.
A solver that iterates on $\alpha$, as SDPB does, must carry the cancellation through every iteration, in \emph{multiple precision}.

\ifdefined\sconeFamiliesTableDone\else
\gdef\sconeFamiliesTableDone{}
\begin{table}[t!]
\centering
\small
\renewcommand{\arraystretch}{1.08}
\begin{tabular*}{\linewidth}{@{}l@{\extracolsep{\fill}}rrrrrr@{}}
\toprule
 & & & \multicolumn{2}{c}{SDPB} & \multicolumn{2}{c}{\texttt{scone}} \\
\cmidrule(lr){4-5}\cmidrule(l){6-7}
problem & unknowns & constraints & bits & time (s) & time (s) & ratio \\
\midrule
\multicolumn{7}{@{}l}{\emph{One massive scalar}~\cite{EliasMiro:2026utl}} \\
$N=8$ & 131 & 5571 & 320 & 51.2 & 2.18 & 23 \\
$N=10$ & 205 & 4957 & 384 & 72.0 & 3.06 & 24 \\
$N=12$ & 295 & 5855 & 600 & 132.7 & 5.05 & 26 \\
$N=14$ & 401 & 6521 & 600 & 207.5 & 8.37 & 25 \\
$N=16$ & 523 & 7254 & 600 & 306.6 & 12.6 & 24 \\
$N=18$ & 661 & 7889 & 600 & 432.2 & 19.0 & 23 \\
$N=20$ & 815 & 8659 & 600 & 621.3 & 26.5 & 23 \\
\specialrule{0.25pt}{2.5pt}{2.5pt}
\multicolumn{7}{@{}l}{\emph{Dual bound}~\cite{Guerrieri:2021tak}, by the highest even and odd spin} \\
$(0,0)$ & 61 & 9637 & 128 & 31.4 & 1.34 & 23 \\
$(0,1)$ & 65 & 9637 & 128 & 31.5 & 1.42 & 22 \\
$(2,1)$ & 124 & 10638 & 128 & 56.8 & 2.87 & 20 \\
$(6,3)$ & 240 & 12640 & 192 & 108.5 & 16.4 & \textcolor{red!75!black}{6.6} \\
\specialrule{0.25pt}{2.5pt}{2.5pt}
\multicolumn{7}{@{}l}{\emph{Massless pions}~\cite{Guerrieri:2020bto}} \\
$N=12$ & 129 & 21000 & 192 & 191.8 & 15.8 & 12 \\
$N=14$ & 171 & 21000 & 192 & 227.0 & 18.8 & 12 \\
$N=16$ & 219 & 21000 & 192 & 273.4 & 22.4 & 12 \\
$N=18$ & 273 & 21000 & 192 & 330.8 & 29.9 & 11 \\
$N=20$ & 333 & 21000 & 192 & 393.3 & 35.8 & 11 \\
$N=22$ & 399 & 21000 & 192 & 464.3 & 42.3 & 11 \\
$N=23$ & 434 & 21000 & 192 & 506.8 & 48.1 & 11 \\
\specialrule{0.25pt}{2.5pt}{2.5pt}
\multicolumn{7}{@{}l}{\emph{Two particles in two dimensions}~\cite{Homrich:2019cbt}} \\
$M=32$ & 158 & 1446 & 192 & 34.3 & 2.38 & 14 \\
$M=64$ & 318 & 2459 & 192 & 83.5 & 7.91 & 11 \\
$M=128$ & 638 & 4114 & 192 & 242.2 & 36.9 & \textcolor{red!75!black}{6.6} \\
$M=256$ & 1278 & 7050 & 192 & 782.5 & 174.2 & \textcolor{red!75!black}{4.5} \\
\specialrule{0.25pt}{2.5pt}{2.5pt}
\multicolumn{7}{@{}l}{\emph{Ten-dimensional supergravity}~\cite{HaringArmanini:toappear}} \\
smaller file & 113 & 9828 & 640 & 325.0 & 19.0 & 17 \\
larger file & 277 & 9828 & 640 & 627.4 & 49.0 & 13 \\
\bottomrule
\end{tabular*}

\smallskip
{\footnotesize\raggedright
Pions: SDPB runs on its best input (Section~\ref{sec:benchsummary}).\quad
Supergravity: two faster settings of SDPB are left out (Section~\ref{sec:protocol}).\quad
In red: the ratios below 10 (Section~\ref{sec:gain}).\par}
\caption{The 24 problems: both solvers on the same constraints, each on one node of 64 cores and timed over its whole command. SDPB runs at the fastest setting that we found, at the precision asked, in bits. \texttt{scone} runs with its default options and is asked for the same accuracy as SDPB; it reads its cone file, and for supergravity SDPB's own file. Ratio: the time of SDPB over that of \texttt{scone}.}
\label{tab:families}
\end{table}
\fi

Two routes to lower the precision needed for numerics already exist.
The first keeps the ansatz and the solver SDPB, and rescales each constraint~\cite{Ferretti:2026iij}.
The second uses that a disc is a \emph{second-order cone} constraint~\cite{LoboEtAl1998}, and a linear objective under such constraints a \emph{cone programme}.
It replaces the amplitude by its dispersive representation, and the analytic ansatz \eqref{eq:rho-ansatz} by the values of the discontinuity at interpolation points, which do not cancel, and gives the problem to a general cone solver at machine precision~\cite{He:2018uxa,Cordova:2019lot,He:2021eqn,He:2024nwd,Cordoba:2025wnv}.
The first route still carries the cancellations through SDPB; the second avoids them by giving up the ansatz.

\texttt{scone} keeps the ansatz and solves \eqref{eq:instance} as it stands.
It changes two things: the unknowns and the arithmetic.
First, it collects all the constraints in one real matrix $A$, the \emph{constraint matrix}: in \eqref{eq:instance} its rows are $\mathrm{Re}\,f_j$, $\mathrm{Im}\,f_j$ and $p_i$, and Section~\ref{sec:digits} describes it in general.
It then computes once, in high precision, the \emph{QR factorization} of this matrix,
\begin{equation}\label{eq:QR}
A=Q\,R\,,\qquad Q^{T}Q=\mathbf{1}\,,\qquad \tilde \alpha=R\,\alpha\,,
\end{equation}
with $R$ triangular, and takes $\tilde \alpha$ as its unknowns.
The constraints depend on $\alpha$ only through $A\,\alpha=Q\,\tilde \alpha$, and the columns of $Q$ are orthonormal, so nothing cancels: $|Q\,\tilde \alpha|=|\tilde \alpha|$. 
The cancellations now sit in $R$, which is computed once.
Second, with the new unknowns the iterations of the solver, an interior-point method (Section~\ref{sec:ipm}), run almost entirely in \emph{double-double} arithmetic, in which each number is stored as a pair of machine numbers and carries about 32 decimal digits, twice the 16 of ordinary double precision.
The timings suggest that most of the gain of the algorithm is this arithmetic.

What is new is that the cancellations of the ansatz are removed: the $\rho$-series ansatz itself is solved with iterations at low precision, and the answer is certified.
The ingredients used in this paper have precedents: solvers that iterate in double-double or beyond~\cite{Nakata2010,PoulsonEtAl2013,Elemental:software,CoeyKapelevichVielma2022,GoulartChen2026}, changes of scale or basis that save digits~\cite{CastedoEcheverri:2016fxt,SDPB:TwoSetEncoding,He:2024nwd,LeijenhorstDeLaat2024,Chang:2025mwt,Ghosh:2026dse}, and bounds verified after the solve~\cite{Jansson2004,JanssonChaykinKeil2007,HaerterJanssonLange2012,Reehorst:2026vqe}.
Two of them are the closest to our work.
The authors of SDPB suggested `a clever change of basis' and high precision `only used near the end'~\cite{Landry:2019qug}.
And SDPB's experimental program \texttt{outer\_limits} changes the unknowns of sampled constraints by a singular value decomposition, to reduce the precision required~\cite{SDPB:OuterLimits}.
To our knowledge the combination is new: one change of the unknowns computed in high precision, iterations in double-double, and a certificate.

We timed both solvers on the same constraints, each on one node, with SDPB at the fastest setting that we found for each problem.
Table~\ref{tab:families} lists the 24 problems, of five families.
With default options, and asked for the same accuracy as SDPB, \texttt{scone} reaches SDPB's optimum 10 to 26 times sooner on 21 of them.
On the other three the ratio is lower, 4.5 to 6.6, for a reason that we discuss in Section~\ref{sec:gain} (in red in the table).
In every family the objectives agree to within the accuracy asked.
Two of the families bound the same coupling $c_0$ from its two sides, an ansatz from above and a dual formulation from below, and together they give $-8.09\le\min c_0\le-7.06$. 

A solver stops at some point and declares it optimal, and with rounded arithmetic this declaration can be wrong.
For this reason \texttt{scone} ends every run with two checks in high precision: it verifies that the point it returns satisfies every constraint of the input file, and it proves that no allowed point can do better by more than the accuracy asked.
We call this proof a \emph{certificate} (Section~\ref{sec:stop}).

SDPB's input, a \emph{matrix file}, writes every constraint as a symmetric matrix that must be positive semidefinite.
The input of \texttt{scone}, a \emph{cone file}, states each constraint in its own form, one of the eight kinds of Table~\ref{tab:records}.
\texttt{scone} also reads SDPB's matrix file when its matrices do not depend on a continuous variable, and writes SDPB's output folder, so that for a user of SDPB only one command changes (Appendix~\ref{sec:sdpb}).

Constraints polynomial in a continuous variable, which SDPB takes as they are, can also be given to \texttt{scone}, but we have not tested it extensively on them (Section~\ref{sec:polybench}).
While this paper was being prepared we learned that Balt van Rees and Daren Wang have built a separate solver that addresses exactly this class of problems~\cite{vanReesWang:toappear}.

Section~\ref{sec:formulation} writes a bootstrap problem as a cone programme, and Section~\ref{sec:algorithm} explains one run of \texttt{scone}, stage by stage.
Section~\ref{sec:benchmarks} gives the times.
The appendices hold the details: the input format and the passage from SDPB (Appendix~\ref{sec:format}), the certificate and its proof (Appendix~\ref{sec:certificate}), the algorithm (Appendix~\ref{sec:algdetails}), and the validation tests (Appendix~\ref{sec:validation}).
The code is available under the MIT licence at \url{https://github.com/andreaguerr/scone}.

\section{The problem in its natural form}\label{sec:formulation}

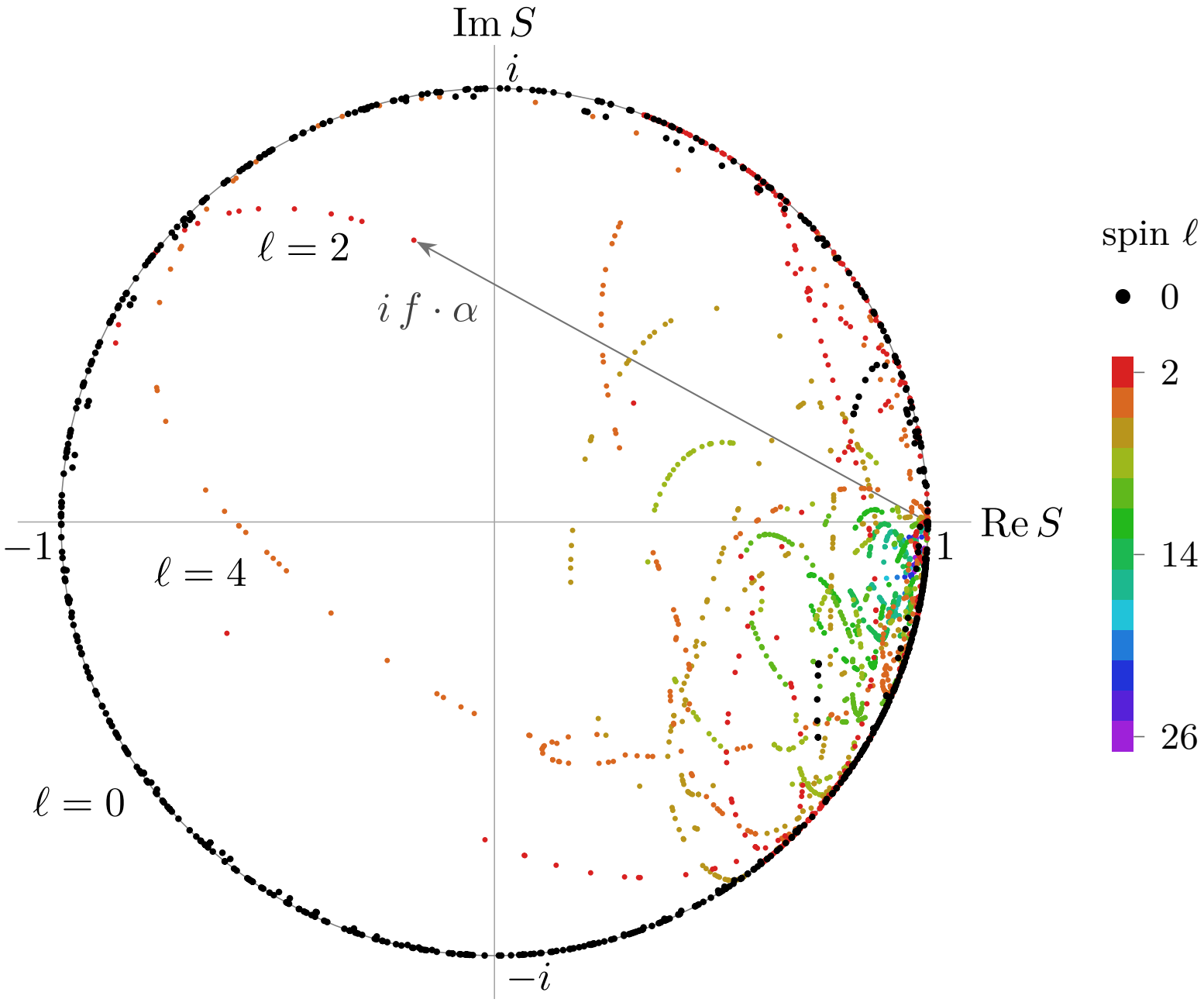
\begin{figure}[t!]
\centering
\begin{tikzpicture}[x=3.7cm,y=3.7cm,font=\small,>={Stealth[length=1.7mm]}]
  \definecolor{ucdark}{rgb}{0.14,0.35,0.70}
  \definecolor{uclight}{rgb}{0.57,0.75,0.94}
  \colorlet{ucl0}{black}
  \definecolor{ucl2}{rgb}{0.850,0.128,0.128}
  \definecolor{ucl4}{rgb}{0.850,0.409,0.128}
  \definecolor{ucl6}{rgb}{0.720,0.585,0.108}
  \definecolor{ucl8}{rgb}{0.616,0.720,0.108}
  \definecolor{ucl10}{rgb}{0.377,0.720,0.108}
  \definecolor{ucl12}{rgb}{0.139,0.720,0.108}
  \definecolor{ucl14}{rgb}{0.108,0.720,0.316}
  \definecolor{ucl16}{rgb}{0.108,0.720,0.555}
  \definecolor{ucl18}{rgb}{0.128,0.763,0.850}
  \definecolor{ucl20}{rgb}{0.128,0.482,0.850}
  \definecolor{ucl22}{rgb}{0.128,0.200,0.850}
  \definecolor{ucl24}{rgb}{0.337,0.128,0.850}
  \definecolor{ucl26}{rgb}{0.619,0.128,0.850}
  \def\ucradius{0.65pt}%
  \def\ucradiuszero{0.8pt}%
  \def\ucdatafile{unitarity-circle.dat}%
  \draw[black!35,line width=0.3pt] (-1.1,0) -- (1.1,0);
  \draw[black!35,line width=0.3pt] (0,-1.1) -- (0,1.1);
  \draw[black!50,line width=0.3pt] (0,0) circle[radius=1];
  \node[anchor=west,inner sep=2pt] at (1.1,0) {$\mathrm{Re}\,S$};
  \node[anchor=south,inner sep=2pt] at (0,1.1) {$\mathrm{Im}\,S$};
  \node[anchor=north west,inner sep=1.5pt] at (1.0,-0.01) {$1$};
  \node[anchor=north east,inner sep=1.5pt] at (-1.0,-0.01) {$-1$};
  \node[anchor=south west,inner sep=1.5pt] at (0.01,1.0) {$i$};
  \node[anchor=north west,inner sep=1.5pt] at (0.01,-1.0) {$-i$};
  \draw[black!55,line width=0.4pt,->] (1,0) -- (-0.180,0.6466);
  \node[black!75,anchor=north east,inner sep=1.5pt] at (-0.02,0.545) {$i\,f\cdot \alpha$};
  \ifdefined\ucfile\else\newread\ucfile\fi
  \def\ucpar{\par}%
  \def\uccurrent{none}%
  \let\ucnow\ucradius
  \def\ucpoint#1 #2 #3 #4 #5 \relax{%
    \def\ucthis{#1}%
    \ifx\ucthis\uccurrent\else
      \pgfusepath{fill}%
      \pgfsetfillcolor{ucl#1}%
      \ifnum#1=0 \let\ucnow\ucradiuszero \else \let\ucnow\ucradius \fi
      \let\uccurrent\ucthis
    \fi
    \pgfpathcircle{\pgfpointxy{#3}{#4}}{\ucnow}}%
  \def\ucnext{%
    \ifeof\ucfile \let\ucgo\relax \else
      \read\ucfile to\ucline
      \ifx\ucline\ucpar\else\ifx\ucline\empty\else
        \expandafter\ucpoint\ucline\relax
      \fi\fi
      \let\ucgo\ucnext
    \fi \ucgo}%
  \openin\ucfile=\ucdatafile\relax
  \ifeof\ucfile \errmessage{\ucdatafile\space not found: compile from the folder paper/}\fi
  \ucnext
  \pgfusepath{fill}%
  \closein\ucfile
  \node[anchor=north east,inner sep=1pt] at (-0.84,-0.60) {$\ell=0$};
  \node[anchor=north,inner sep=2pt] at (-0.44,0.69) {$\ell=2$};
  \node[anchor=north east,inner sep=1pt] at (-0.56,-0.07) {$\ell=4$};
  \node[anchor=south west,inner sep=0pt,font=\footnotesize] at (1.40,0.62) {spin $\ell$};
  \fill[ucl0] (1.45,0.52) circle[radius=1.8pt];
  \node[anchor=west,inner sep=0pt,font=\footnotesize] at (1.535,0.52) {0};
  \foreach \l [count=\k from 0] in {2,4,...,26} {
    \fill[ucl\l] (1.425,{0.38-0.07*\k}) rectangle (1.475,{0.31-0.07*\k});
  }
  \foreach \l/\k in {2/0,14/6,26/12} {
    \draw[black!60,line width=0.3pt] (1.475,{0.345-0.07*\k}) -- (1.50,{0.345-0.07*\k});
    \node[anchor=west,inner sep=0pt,font=\footnotesize] at (1.535,{0.345-0.07*\k}) {\l};
  }
\end{tikzpicture}
\caption{The 3173 unitarity discs of the problem \eqref{eq:instance}, one massive scalar at
$N=8$, at the optimum found by \texttt{scone}. Each dot is the partial wave $S=1+i\,f\cdot \alpha$ of one even spin
$\ell\le26$ at one sampled energy: spin 0 in black, the others coloured from red ($\ell=2$) through green to
violet ($\ell=26$). The dots of spin 0 lie on the circle, where unitarity is saturated, except at high
energies; the higher the spin, the closer the dots are to $S=1$. The arrow shows the cancellation for one dot: it is
the sum $i\,f\cdot \alpha$ of 131 terms, one for each unknown, the largest of size
$2.8\times 10^{35}$, and the sum has length 1.35.}
\label{fig:circle}
\end{figure}

In this section we write an $S$-matrix bootstrap problem in the form in which \texttt{scone} solves it, and explain what SDPB solves instead.
The starting point is that the ansatz for the amplitude is linear in its real unknowns $\alpha_k$.
Consider, for example, the $2\to 2$ scattering amplitudes for identical scalars with mass $m$ in $d$ dimensions, as in eq.~\eqref{eq:rho-ansatz}
\begin{equation}\label{eq:ansatz}
T(s,t)=\sum_{k=1}^{n} \alpha_k\,T_k(s,t)\,,
\end{equation}
with $T_k$ fixed analytic and crossing-symmetric functions of the Mandelstam invariants $s$ and $t$, the basis elements chosen to expand the amplitude~\cite{Paulos:2017fhb}.
Projecting on total angular momentum $\ell$ (which we often call spin) at fixed energy $s$ preserves this linearity
\begin{equation}\label{eq:Srow}
S_\ell(s)=1+i\,f_\ell(s)\cdot \alpha\,,\qquad f_\ell(s)\cdot \alpha=\sum_{k=1}^{n} f_{\ell,k}(s)\,\alpha_k\,,
\end{equation}
where the complex row vector $f_\ell(s)$ contains the projections of the $T_k$, phase-space factor included
\begin{equation}
    f_{\ell,k}(s)=\frac{\mathcal{N}_d}{2}\,\frac{(s-4m^2)^{\frac{d-3}{2}}}{\sqrt{s}}\int_{-1}^1  (1-\xi^2)^{\frac{d-4}{2}}\, P_\ell^{(d)}(\xi)\, T_k\big(s, t(s,\xi)\big)\, d\xi\,,
\end{equation}
where $\xi$ is the cosine of the scattering angle, $t(s,\xi)=\tfrac{4m^2-s}{2}(1-\xi)$, and the partial waves in $d$ dimensions and their normalization are~\cite{Correia:2020xtr}
\begin{equation}
P_\ell^{(d)}(\xi)={}_2F_1\Big(-\ell,\,\ell+d-3;\,\frac{d-2}{2};\,\frac{1-\xi}{2}\Big)\,,\qquad
\mathcal{N}_d=\frac{(16\pi)^{\frac{2-d}{2}}}{\Gamma\big(\frac{d-2}{2}\big)}\,.
\end{equation}
The ansatz is automatically crossing symmetric, and analytic.

The missing constraint is unitarity of each partial wave S-matrix $|S_\ell(s)|\le 1$, for any $\ell=0,...,\infty$ and any energy $s>4m^2$.
Dropping the labels and expanding the modulus gives two forms,
\begin{equation}\label{eq:disc}
|1+i\,f\cdot \alpha|\le 1
\qquad\Longleftrightarrow\qquad
2\,\mathrm{Im}(f\cdot \alpha)\ge|f\cdot \alpha|^2\,.
\end{equation}
So $S$ lies in the unit disc, and $f\cdot \alpha$ in the disc of radius one centred at $i$.
Figure~\ref{fig:circle} shows the values of $S_\ell(s)$ of the example \eqref{eq:instance} at its optimum: the dots of spin 0 run round the circle, where unitarity is almost saturated, and leave it only at high energies.

Two things are not manifest in Figure~\ref{fig:circle}.
The first is the range of sizes: near the threshold $s=4m^2$, $S_\ell(s)-1$ vanishes as $(s-4m^2)^{\ell+(d-3)/2}$ in $d$ spacetime dimensions, that is $(s-4m^2)^{\ell+1/2}$ for $d=4$, so that the sums $f\cdot \alpha$ can span even $\sim 250$ orders of magnitude.
Every constraint is therefore typically rescaled, so that a tiny partial wave keeps as many digits as one of order one.
The second is the cancellation of Section~\ref{sec:introduction}: every dot product is the small remainder of a sum of huge terms, and the arrow in Figure~\ref{fig:circle} is one such sum.

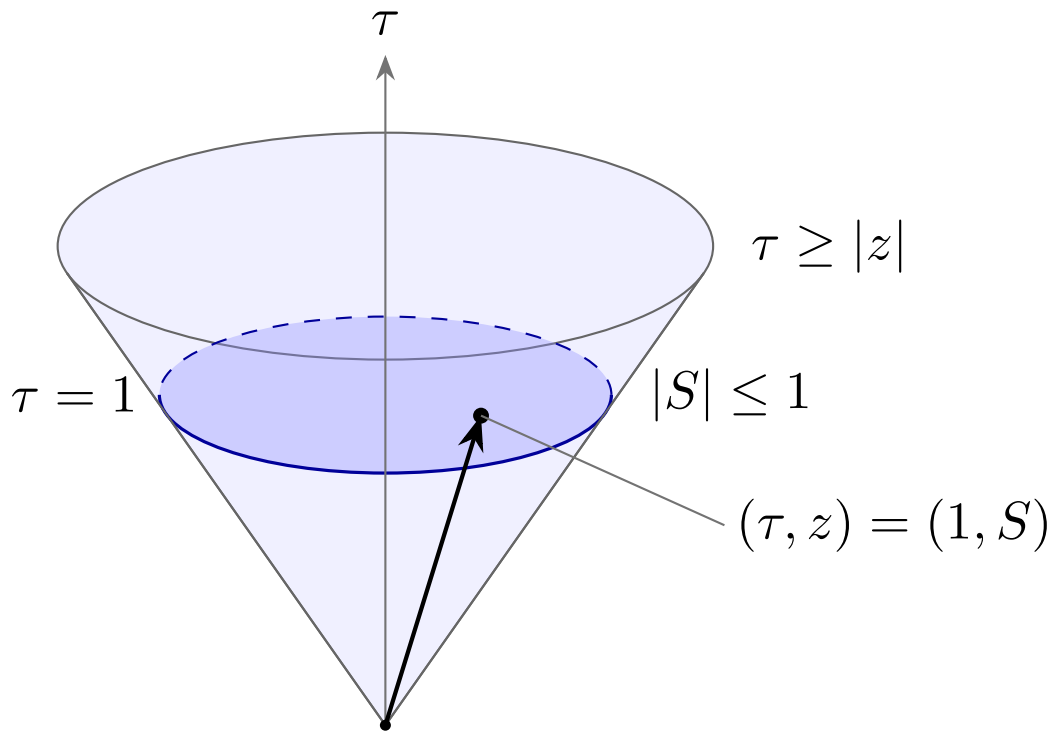
\begin{figure}[t!]
\centering
\begin{tikzpicture}[>=Stealth, font=\small, scale=1.15]
  \def\top{1.45}
  \fill[blue!6] (0,0) -- ({-1.263*\top},{1.793*\top}) -- ({1.263*\top},{1.793*\top}) -- cycle;
  \fill[blue!6] (0,{1.9*\top}) ellipse [x radius={1.3*\top}, y radius={0.45*\top}];
  \draw[black!60] (0,{1.9*\top}) ellipse [x radius={1.3*\top}, y radius={0.45*\top}];
  \draw[black!60] (0,0) -- ({-1.263*\top},{1.793*\top});
  \draw[black!60] (0,0) -- ({1.263*\top},{1.793*\top});
  \fill[blue!45, fill opacity=0.35] (0,1.9) ellipse [x radius=1.3, y radius=0.45];
  \draw[blue!60!black, dashed] (1.3,1.9) arc [start angle=0, end angle=180, x radius=1.3, y radius=0.45];
  \draw[blue!60!black, semithick] (-1.3,1.9) arc [start angle=180, end angle=360, x radius=1.3, y radius=0.45];
  \draw[black!60] (0,0) -- ({-1.263*\top},{1.793*\top});
  \draw[black!60] (0,0) -- ({1.263*\top},{1.793*\top});
  \draw[->, black!55] (0,0) -- (0,{1.9*\top+1.1}) node[above, black] {$\tau$};
  \node[anchor=east, inner sep=2pt] at (-1.36,1.9) {$\tau=1$};
  \coordinate (S) at (0.55,1.78);
  \draw[->, thick] (0,0) -- (S);
  \fill (S) circle [radius=1.3pt];
  \draw[black!55, thin] (S) -- (1.95,1.15);
  \node[anchor=west, inner sep=2pt] at (1.95,1.15) {$(\tau,z)=(1,S)$};
  \node[anchor=west] at (1.4,1.9) {$|S|\le 1$};
  \node[anchor=west] at ({1.3*\top+0.1},{1.9*\top}) {$\tau\ge|z|$};
  \fill (0,0) circle [radius=0.9pt];
\end{tikzpicture}
\caption{The second-order cone $\tau\ge|z|$, with $z$ complex and $\tau$ real. Its slice at $\tau=1$ is the unit disc: the unitarity condition \eqref{eq:disc} puts the point $(\tau,z)=(1,S)$, with $S=1+i\,f\cdot \alpha$, in the cone.}
\label{fig:cone}
\end{figure}

The disc in \eqref{eq:disc} is a convex constraint: it is the \emph{second-order cone} condition $\tau\ge|z|$ of Section~\ref{sec:introduction}, with $(\tau,z)=(1,\,1+i\,f\cdot \alpha)$, drawn in Figure~\ref{fig:cone}.
The other conditions that typically appear in the S-matrix bootstrap are convex too.
There are linear inequalities, $c+p\cdot \alpha\ge0$, as in the example \eqref{eq:instance}~\cite{EliasMiro:2022xaa,Correia:2025uvc,Correia:2020xtr}.
There are coupled channels, where the $2\to2$ S-matrix is an actual matrix $S$ and unitarity requires $1-S S^\dagger \succeq 0$, or equivalently that its largest singular value is at most one, $\sigma_{\max}(S)\le1$~\cite{Homrich:2019cbt}.
For a symmetric $S$ this is one more matrix that must be positive semidefinite,
\begin{equation}\label{eq:coupled}
\sigma_{\max}(S)\le1
\qquad\Longleftrightarrow\qquad
\mathbf{1}+\begin{pmatrix}\mathrm{Re}\,S & \mathrm{Im}\,S\\ \mathrm{Im}\,S & -\mathrm{Re}\,S\end{pmatrix}\succeq0\,,
\end{equation}
since the eigenvalues of this real symmetric matrix are $1\pm\sigma_i$, with $\sigma_i$ the singular values of $S$; this is how \texttt{scone} imposes it.
There are additional matrices that must be \emph{positive semidefinite}, $M\succeq0$, such as the sky unitarity conditions~\cite{Guerrieri:2022sod,Hebbar:2020ukp}.
And there are the second-order cones of dual formulations~\cite{Cordova:2019lot,He:2021eqn}.
\texttt{scone} takes the problem in this form: one only passes it the constraints as they are, discs, linear inequalities, matrices and cones, one record for each (Table~\ref{tab:records}).

The optimization problem is therefore a \emph{cone programme},
\begin{problembox}{The cone programme}
\begin{equation}\label{eq:problem}
\begin{aligned}
\text{maximize}\quad & b\cdot \alpha\quad\text{over } \alpha\in\mathbb{R}^n\,,\\
\text{subject to}\quad
 & |1+i\,f_j\cdot \alpha|\le1 && \text{(unitarity discs, } j=1,\dots,J)\,,\\
 & c_i+p_i\cdot \alpha\ge0 && \text{(linear inequalities, } i=1,\dots,I)\,,\\
 & \sigma_{\max}\big(S(\alpha)\big)\le1 && \text{(each set of coupled channels)}\,,\\
 & M(\alpha)\succeq0 && \text{(each matrix block)}\,,\\
 & \tau(\alpha)\ge|z(\alpha)| && \text{(each second-order cone)}\,.
\end{aligned}
\end{equation}
\end{problembox}
Here $S$, $M$, $\tau$ and $z$ are affine functions of $\alpha$ (constants plus terms linear in $\alpha$).
The index $j$ labels both a spin and an energy: unitarity at all energies is replaced by a finite sample.
A vector $\alpha$ that satisfies every constraint is called \emph{allowed}; the allowed vectors form the \emph{allowed region}.
Linear equalities do not appear in \eqref{eq:problem}: they can be solved once, $\alpha=\alpha_0+Z\beta$ with the columns of $Z$ spanning their null space, which leaves a problem of the same form in fewer unknowns $\beta$.
This may be done when the input is written; \texttt{scone} also does it itself as it reads the file (Appendix~\ref{sec:reading}), so that a cone file can state an equality constraint as one.

SDPB, originally designed for the conformal bootstrap, instead receives a polynomial matrix programme~\cite{Simmons-Duffin:2015qma,Landry:2019qug}: symmetric matrices, linear in $\alpha$ and polynomial in a variable $x$, that must be positive semidefinite for all $x\ge0$.
In S-matrix bootstrap problems the constraints are typically not polynomial in the energy: they contain square roots and logarithms, so the energy is sampled.
A sampled disc constraint becomes a $2\times2$ matrix independent of $x$~\cite{Paulos:2017fhb,EliasMiro:2022xaa},
\begin{equation}\label{eq:twobytwo}
\begin{pmatrix}
1-\tfrac12\,\mathrm{Im}\,\phi & \mathrm{Re}\,\phi\\[2pt]
\mathrm{Re}\,\phi & 2\,\mathrm{Im}\,\phi
\end{pmatrix}\succeq0\,,\qquad \phi=f\cdot \alpha\,,
\end{equation}
whose determinant is $2\,\mathrm{Im}\,\phi-|\phi|^2$, as in~\eqref{eq:disc} (Appendix~\ref{sec:matrixfiles}).
We call the input of SDPB's converter \texttt{pmp2sdp} a \emph{matrix file}, and the input of \texttt{scone}, which states \eqref{eq:problem} literally, one record per constraint, a \emph{cone file}; \texttt{scone} also reads a matrix file whose matrices do not depend on $x$ (Section~\ref{sec:sdpb}).

In summary, our problems typically have a linear objective in a few hundred unknowns, a few thousand at most, and thousands of small convex constraints.
\texttt{scone} is designed for this structure: by choice, each constraint is a matrix of size up to 64.
In this form the only difficulty is the cancellation hidden in the sums $f\cdot \alpha$, which we address in Section~\ref{sec:algorithm}.

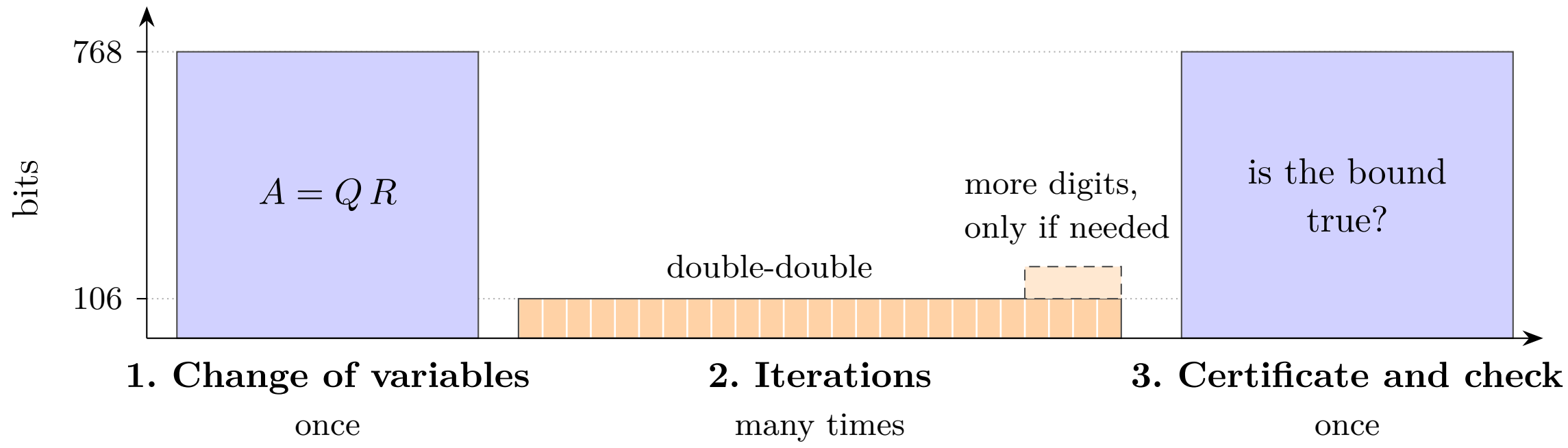
\begin{figure}[t!]
\centering
\begin{tikzpicture}[x=0.97cm,y=0.0036cm,>={Stealth[length=2mm]},font=\small]
  \colorlet{sconehi}{blue!18}
  \colorlet{sconedd}{orange!35}
  \foreach \b in {106,768} {
    \draw[black!30,densely dotted] (0,\b) -- (13.6,\b);
    \draw (0,\b) -- (-0.1,\b) node[left,font=\footnotesize] {\b};
  }
  \filldraw[fill=sconehi,draw=black!70] (0.3,0) rectangle (3.3,768);
  \node at (1.8,384) {$A=Q\,R$};
  \fill[sconedd] (3.7,0) rectangle (9.7,106);
  \foreach \k in {0,...,24} { \draw[white,line width=0.5pt] ({3.7+0.24*\k},0) -- ({3.7+0.24*\k},106); }
  \draw[black!70] (3.7,0) rectangle (9.7,106);
  \filldraw[fill=orange!18,draw=black!70,densely dashed] (8.74,106) rectangle (9.7,192);
  \node[anchor=south west,font=\footnotesize,align=left] at (8.0,215) {more digits,\\only if needed};
  \node[anchor=south,font=\footnotesize] at (6.2,125) {double-double};
  \filldraw[fill=sconehi,draw=black!70] (10.3,0) rectangle (13.6,768);
  \node[align=center] at (11.95,384) {is the bound\\true?};
  \draw[->] (0,0) -- (0,890);
  \draw[->] (0,0) -- (13.9,0);
  \node[rotate=90,anchor=south] at (-0.95,400) {bits};
  \node[anchor=north,align=center] at (1.8,-25) {\textbf{1.\ Change of variables}\\{\footnotesize once}};
  \node[anchor=north,align=center] at (6.7,-25) {\textbf{2.\ Iterations}\\{\footnotesize many times}};
  \node[anchor=north,align=center] at (11.95,-25) {\textbf{3.\ Certificate and check}\\{\footnotesize once}};
\end{tikzpicture}
\caption{The three stages of a run of \texttt{scone} and the precision of each, with heights to scale. High precision, 768 bits, is used at the two ends, where the work is done once; the iterations, repeated many times, run in double-double, 106 bits.}
\label{fig:pipeline}
\end{figure}

\section{The algorithm}\label{sec:algorithm}

This section explains how a run of \texttt{scone} goes.
A run has three stages, shown in Figure~\ref{fig:pipeline}: a change of variables in high precision, once; the iterations in double-double, many times; and a certificate and a final check, in high precision, once.
We first explain how an interior-point iteration works and why it would need many digits; we then go through the three stages, with the problem \eqref{eq:instance} as the example.

\subsection{Interior-point method}\label{sec:ipm}

\begin{figure}[t!]
\centering
\begin{tikzpicture}[x=6cm,y=6cm,font=\footnotesize,>={Stealth[length=1.7mm]}]
  \colorlet{cpath}{blue!70!black}
  \begin{scope}
    \clip (-1.1,-0.2) rectangle (1.1,0.5);
    \fill[green!55!black!16] (0,1) circle[radius=1];  %
  \end{scope}
  \draw[black,line width=0.6pt] ({-sqrt(3)/2},0.5) arc[start angle=210,end angle=330,radius=1] -- cycle;
  \node[anchor=south,inner sep=2pt] at (-0.40,0.5) {$\alpha_2=1/2$};
  \node[anchor=north east,inner sep=1pt] at (-0.50,0.10) {$|S|=1$};
  \node[green!35!black] at (-0.42,0.33) {allowed region};
  \draw[->,black!70] (-1.0,-0.08) -- (1.08,-0.08) node[right] {$\alpha_1$};
  \draw[->,black!70] (-1.0,-0.08) -- (-1.0,0.66) node[above] {$\alpha_2$};
  \draw[black!70] (0,-0.08) -- (0,-0.095) node[below] {$0$};
  \draw[black!70] ({sqrt(3)/2},-0.08) -- ({sqrt(3)/2},-0.095) node[below] {$\sqrt3/2$};
  \draw[black!70] (-1.0,0) -- (-1.015,0) node[left] {$0$};
  \draw[black!70] (-1.0,0.5) -- (-1.015,0.5) node[left] {$1/2$};
  \draw[cpath,line width=1.1pt] plot file {central-path.dat};
  \draw[black,fill=white,line width=0.6pt] (0,0.2324) circle[radius=1.8pt];
  \node[anchor=north east,inner sep=3pt] at (0,0.2324) {$\mu\to\infty$};
  \foreach \p in {(0.1945,0.2430),(0.4462,0.2904),(0.6801,0.3784),(0.7967,0.4467)}
    \fill[cpath] \p circle[radius=1.5pt];
  \node[anchor=south,inner sep=3pt,cpath] at (0.1945,0.2430) {$\mu=1$};
  \node[anchor=south,inner sep=3pt,cpath] at (0.4462,0.2904) {$1/3$};
  \node[anchor=south east,inner sep=2pt,cpath] at (0.6801,0.3784) {$1/9$};
  \fill[black] ({sqrt(3)/2},0.5) circle[radius=2.2pt];
  \node[anchor=south west,inner sep=2pt] at ({sqrt(3)/2},0.505) {optimum};
  \draw[black!45,densely dashed,line width=0.3pt] (0.7967,0.4467) -- (0.7967,0.17);
  \draw[black!45,densely dashed,line width=0.3pt] ({sqrt(3)/2},0.5) -- ({sqrt(3)/2},0.17);
  \draw[cpath,line width=0.9pt] (0.7967,0.17) -- (0.9078,0.17);
  \draw[cpath,line width=0.9pt] (0.7967,0.155) -- (0.7967,0.185);
  \draw[cpath,line width=0.9pt] (0.9078,0.155) -- (0.9078,0.185);
  \fill[black] ({sqrt(3)/2},0.17) circle[radius=1.1pt];
  \node[anchor=north,inner sep=3pt,cpath] at (0.852,0.155) {bracket at $\mu=1/27$};
\end{tikzpicture}
\caption{The central path of the example: maximize $\alpha_1$ under one unitarity disc, $|S|\le1$ with
$S=(1-\alpha_2)+i\,\alpha_1$, and one linear inequality, $\alpha_2\le1/2$ (green: the allowed region). For each barrier weight $\mu$ the maximum of
\eqref{eq:barrier-example} is one point of the blue line: for large $\mu$ it lies in the middle of the region (open dot), and
as $\mu$ decreases it moves into the corner $(\sqrt3/2,\,1/2)$, the optimum, where both constraints saturate. The bar under
the corner is the bracket \eqref{eq:bracket} at $\mu=1/27$, from the objective $\alpha_1$ at that point to $\alpha_1+3\mu$:
the optimum lies inside.}
\label{fig:central-path}
\end{figure}
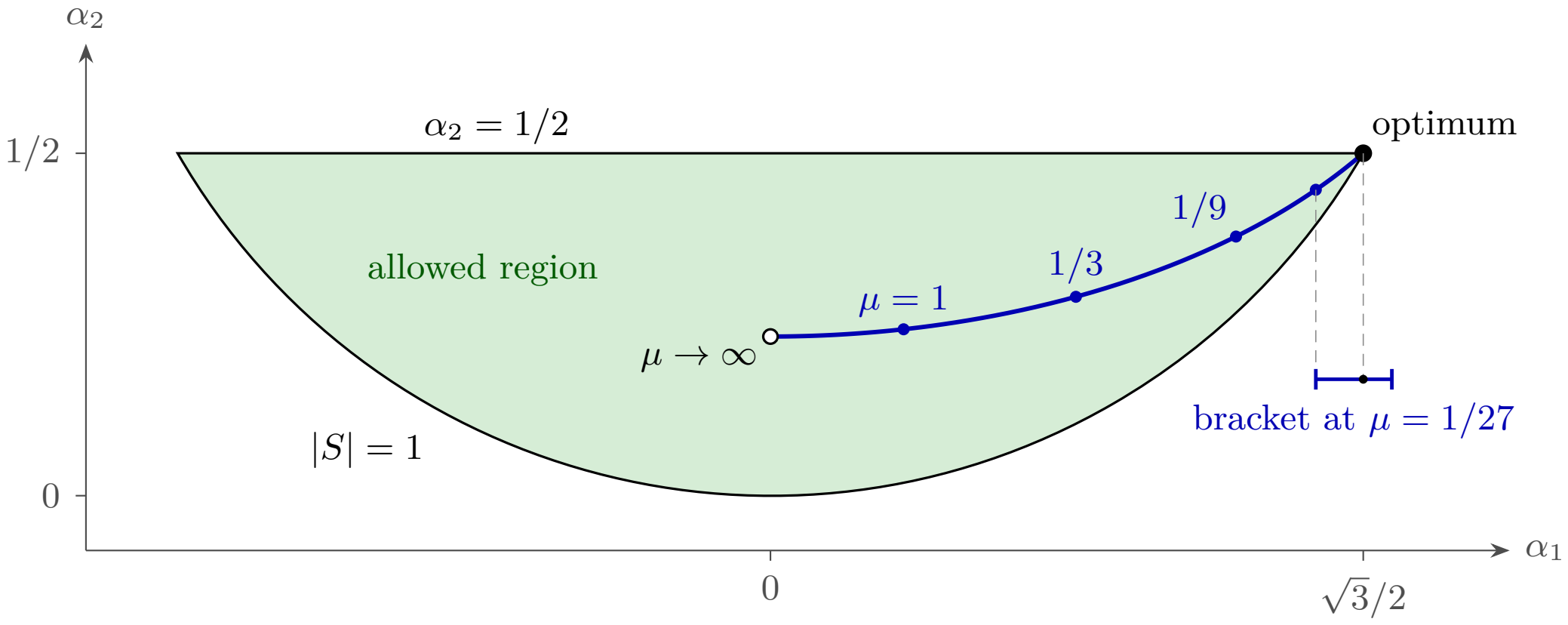

Since the objective is linear and the allowed region convex, the optimum lies on the edge of the region, where some constraints saturate, as the disc constraints of spin zero do in Figure~\ref{fig:circle}.
An \emph{interior-point method} reaches it from inside~\cite{Boyd:2004fnq}, and the iterations of \texttt{scone} are of this kind.
Take first the toy example of Figure~\ref{fig:central-path}, with two unknowns: maximize $\alpha_1$ under one unitarity disc, $|S|\le1$ with $S=(1-\alpha_2)+i\,\alpha_1$, and one linear inequality, $\alpha_2\le1/2$.
The method maximizes over both $\alpha_1$ and $\alpha_2$ the function
\begin{equation}
\mathcal{O}_\mu(\alpha_1,\alpha_2)\;=\;\alpha_1+\mu\,\Big[\log\big(1-|S|^2\big)+\log\big(\tfrac12-\alpha_2\big)\Big]\,,
\label{eq:barrier-example}
\end{equation}
with a \emph{barrier weight} $\mu>0$.
Here $\mu$ is not an unknown: it is a positive parameter, held fixed while $\mathcal{O}_\mu$ is maximized over $\alpha_1$ and $\alpha_2$, so that each value of $\mu$ defines one problem and one maximum.
When a constraint is saturated its logarithm diverges to $-\infty$, so the maximum of $\mathcal{O}_\mu$ stays well inside the allowed region: the two logarithms act as a barrier.
For large $\mu$ this maximum sits in the middle of the region; for smaller and smaller $\mu$ it moves towards the optimum, the corner where both constraints saturate.
The maxima, one for each value of $\mu$, form the \emph{central path}, which ends at the optimum as $\mu\to0$.
The method follows this path: it starts at a large $\mu$ and lowers it step by step.

To generalize this to any problem we need some notation.
We state each constraint $j$ as the condition that a small symmetric matrix $s_j$, an affine function of $\alpha$ called its \emph{slack}, has no negative eigenvalue (the letter $s$ no longer denotes an energy).
For a linear inequality $c+p\cdot \alpha \geq 0$ the slack is the number $c+p\cdot \alpha$; for a disc it is, up to a rescaling, the $2\times2$ matrix \eqref{eq:twobytwo}, whose determinant is $1-|S|^2$.\footnote{This matrix is a way of writing the second-order cone of Figure~\ref{fig:cone}: the symmetric matrix with rows $(\tau+\mathrm{Re}\,z,\ \mathrm{Im}\,z)$ and $(\mathrm{Im}\,z,\ \tau-\mathrm{Re}\,z)$ is positive semidefinite exactly when $\tau\ge|z|$. The disc enters through the barrier $\log(1-|S|^2)$, the standard one for this cone~\cite{Boyd:2004fnq}. SDPB's matrix \eqref{eq:twobytwo} describes the same disc: the two solvers differ in the unknowns and the arithmetic of the iterations, and in when they stop, not in the constraint.}
A point lies inside the region when every slack has positive eigenvalues, and on its edge when one of them vanishes.
The barrier is $\mu\sum_j\log\det s_j$, and at each fixed $\mu>0$ the method maximizes over $\alpha$
\begin{equation}
\mathcal{O}_\mu(\alpha)\;=\;b\cdot \alpha+\mu\sum_j\log\det s_j\,,
\label{eq:barrier}
\end{equation}
which is \eqref{eq:barrier-example} in the example.

We now set to zero the gradient of $\mathcal{O}_\mu$ with respect to $\alpha$, at fixed $\mu$.
Since $\partial_\alpha\log\det s_j=\mathrm{tr}\big(s_j^{-1}\,\partial_\alpha s_j\big)$,
\begin{equation}
\frac{\partial\mathcal{O}_\mu}{\partial \alpha_k}
\;=\;b_k+\sum_j\mathrm{tr}\Big(\mu\,s_j^{-1}\,\frac{\partial s_j}{\partial \alpha_k}\Big)\;=\;0\,.
\label{eq:gradient}
\end{equation}
Each slack is affine in $\alpha$,
\begin{equation}
s_j\;=\;c_j+\sum_{k=1}^{n}A_{j,k}\,\alpha_k\,,\qquad\text{so that}\qquad \frac{\partial s_j}{\partial \alpha_k}=A_{j,k}\,,
\label{eq:slack}
\end{equation}
where $c_j$ and the $A_{j,k}$ are constant matrices of the size of $s_j$.
For all the constraints together we write $s=c+A\,\alpha$: this $A$ is exactly the constraint matrix of \eqref{eq:QR}.
Defining $x_j=\mu\,s_j^{-1}$, equation \eqref{eq:gradient} becomes $b_k+\sum_j\mathrm{tr}\big(x_j\,A_{j,k}\big)=0$ for every $k$, which we write $A^{T}x+b=0$.
The maximum at a given $\mu$ is therefore the solution of
\begin{equation}
s\;=\;c+A\,\alpha\,,\qquad A^{T}x+b\;=\;0\,,\qquad x_j\,s_j\;=\;\mu\,\mathbf{1}\quad\text{for every }j\,.
\label{eq:path}
\end{equation}
The first equation is the definition of the slacks, the second the vanishing of the gradient, the third the definition of $x_j$.
The $x_j$ are the Lagrange \emph{multipliers} of the constraints, and the sum $x\cdot s=\sum_j\mathrm{tr}\,x_js_j$ is the \emph{complementarity}.

These conditions bracket the optimum $\alpha_*$:
\begin{equation}
b\cdot \alpha\;\le\;b\cdot \alpha_*\;\le\;b\cdot \alpha+x\cdot s
\label{eq:bracket}
\end{equation}
(this is also called \emph{weak duality}; see Appendix~\ref{sec:stopfail} for the derivation).
We call this interval the \emph{bracket}.
Its width is $x\cdot s$.
On the central path the third condition of \eqref{eq:path}, $x_j\,s_j=\mu\,\mathbf{1}$, gives $x\cdot s=\mu\sum_j d_j$, with $d_j$ the size of the matrix $s_j$: the width is proportional to $\mu$, so that lowering $\mu$ narrows the bracket around the optimum.
The relative width of the bracket is the \emph{gap}: the accuracy that the user asks for, and the quantity on which the solver stops.
We come back to this bracket in Section~\ref{sec:stop}.

It is not necessary to find the maximum exactly at each $\mu$, since only the end of the path matters.
It is enough to stay close to the path, because the maximum at a slightly smaller $\mu$ is near the previous one, and Newton's method converges fast from a nearby point.
So each iteration lowers $\mu$ by a factor and makes a single \emph{Newton step} towards the new maximum~\cite{Vandenberghe2010}: it linearizes the conditions \eqref{eq:path} around the current point and solves them for the changes of $\alpha$, $s$ and $x$.
As we show in Appendix~\ref{sec:newtondetails}, this amounts to solving $n$ linear equations for the change $\Delta \alpha$ of the unknowns,
\begin{equation}
\big(A^{T}K\,A\big)\,\Delta \alpha\;=\;g\,,
\label{eq:newton}
\end{equation}
where $g$ is the gradient of $\mathcal{O}_\mu$ at the current point, and $K$ is a block-diagonal matrix, with one small square block for each constraint, built from its slack and its multiplier.
For a linear inequality the slack $s_j$ and the multiplier $x_j$ are numbers, and the block of $K$ is the number $x_j/s_j$; on the path, where $x_j=\mu/s_j$, this is $\mu/s_j^{2}$.
For a problem with linear inequalities only, $K$ is therefore diagonal.
Forming the matrix $A^{T}KA$ and solving this system is the main cost of an iteration.
Since a single step does not reach the maximum exactly, the points of a run lie close to the central path, but not on it.

Following the path requires a first point close to it.
In the figure that is the middle of the region, the point of the path at large $\mu$; a bootstrap region may have no such middle.
In \texttt{scone} the iterations therefore begin with Newton steps at a fixed $\mu$, which bring the point onto the path before $\mu$ is lowered: the \emph{centring} of Section~\ref{sec:iteration}.

\paragraph{The example again.}
With these names the example of Figure~\ref{fig:central-path} can be written out in full.
Its two slacks are
\begin{equation}
s_1=\begin{pmatrix} 2-\alpha_2 & \alpha_1\\ \alpha_1 & \alpha_2\end{pmatrix}\,,\qquad s_2=\tfrac12-\alpha_2\,,
\label{eq:example-slacks}
\end{equation}
for the disc and for the linear inequality: $\det s_1=2\alpha_2-\alpha_1^2-\alpha_2^2=1-|S|^2$, so that $\mu\,(\log\det s_1+\log s_2)$ is the barrier of \eqref{eq:barrier-example}.
The multipliers are $x_1=\mu\,s_1^{-1}$ and $x_2=\mu/s_2$, and the vanishing of the gradient, the second condition of \eqref{eq:path}, is two equations for $\alpha_1$ and $\alpha_2$:
\begin{equation}
1-\frac{2\mu\,\alpha_1}{\det s_1}=0\,,\qquad \frac{2\mu\,(1-\alpha_2)}{\det s_1}-\frac{\mu}{\tfrac12-\alpha_2}=0\,.
\label{eq:example-path}
\end{equation}
Their solution for each $\mu$ is a point of the blue line of the figure.
The complementarity is $x\cdot s=\mathrm{tr}\,x_1s_1+x_2s_2=2\mu+\mu=3\mu$, so the bracket \eqref{eq:bracket} reads
\begin{equation}
\alpha_1\;\le\;\frac{\sqrt3}{2}\;\le\;\alpha_1+3\mu\,.
\end{equation}
At $\mu=1/27$ the point of the path has $\alpha_1=0.797$, and the optimum, $\sqrt3/2=0.866$, lies below $0.797+3/27=0.908$: this is the bracket drawn in the figure.

\subsection{Stage 1: where the digits go, and one change of variables}\label{sec:digits}\label{sec:change}

\begin{figure}[t!]
\centering
\begin{tikzpicture}[x=1.15cm,y=1.15cm,>={Stealth[length=2.2mm]},font=\small]
  \colorlet{sconeamp}{blue!70!black}
  \node[anchor=south,font=\small\bfseries] at (-2.0,1.75) {before: the basis of the ansatz};
  \draw[black!22,line width=0.3pt] (-5.35,0) -- (1.7,0);
  \draw[black!22,line width=0.3pt] (0,-0.4) -- (0,1.5);
  \draw[->,black!45,line width=1pt] (0,0) -- (-5,0) node[pos=0.55,below=2pt] {$-\tfrac{1}{\epsilon}\,a_1$};
  \draw[->,black!45,line width=1pt] (-5,0) -- (0,1) node[pos=0.5,above=2pt,sloped] {$+\tfrac{1}{\epsilon}\,a_2$};
  \draw[->,line width=1pt] (0,0) -- (1,0) node[below=2pt] {$a_1$};
  \draw[->,line width=1pt] (0,0) -- (1,0.2) node[above right=-1pt] {$a_2$};
  \draw[->,sconeamp,line width=1.8pt] (0,0) -- (0,1) node[above=1pt] {$(0,1)$};
  \fill (0,0) circle[radius=1.2pt];
  \draw[->,black!70,line width=0.8pt] (2.15,0.5) -- (3.75,0.5) node[midway,above] {$\tilde \alpha=R\,\alpha$};
  \node[anchor=south,font=\small\bfseries] at (5.55,1.75) {after: orthonormal columns};
  \draw[black!22,line width=0.3pt] (4.45,0) -- (6.6,0);
  \draw[black!22,line width=0.3pt] (4.9,-0.4) -- (4.9,1.5);
  \draw[->,line width=1pt] (4.9,0) -- (5.9,0) node[below=2pt] {$q_1$};
  \draw[->,line width=1pt] (4.9,0) -- (4.9,1) node[left=2pt] {$q_2$};
  \draw[->,sconeamp,line width=1.8pt] (5.04,0) -- (5.04,1) node[pos=0.62,right=3pt] {$\tilde \alpha=(0,1)$};
  \fill (4.9,0) circle[radius=1.2pt];
\end{tikzpicture}
\caption{The two-vector example, drawn with $\epsilon=0.2$. Left: the columns $a_1=(1,0)$ and $a_2=(1,\epsilon)$, the partial-wave projections of
two basis functions, are nearly parallel, and the partial waves $(0,1)$ (blue) is the small difference of two long terms
(grey), $(0,1)=-\tfrac1\epsilon\,a_1+\tfrac1\epsilon\,a_2$; for $\epsilon=10^{-10}$ these are $10^{10}$ times longer than it. Right: in the orthonormal basis $q_1$, $q_2$
of the change of variables the same partial waves have coefficients $\tilde \alpha=(0,1)$, and no digit is spent on long
arrows.}
\label{fig:toy}
\end{figure}
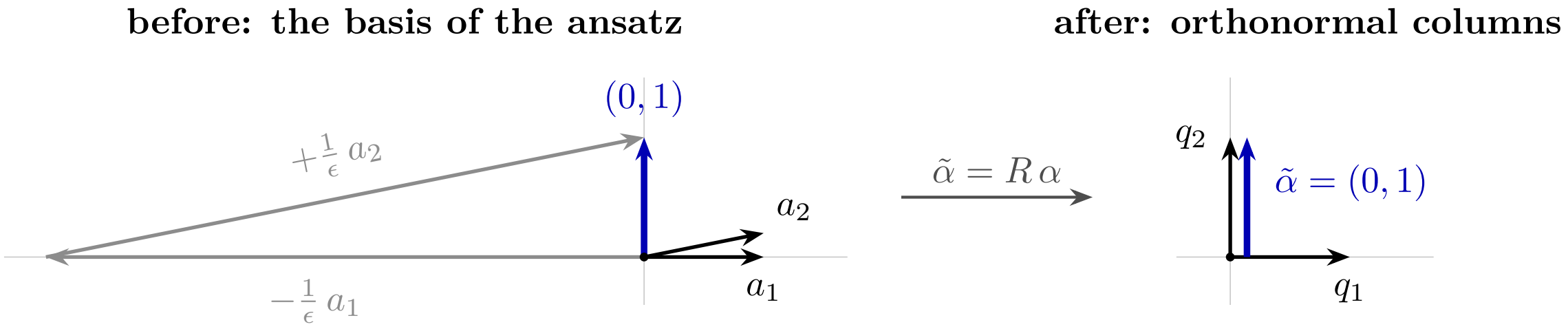

Take an ansatz with two basis functions, $T_1$ and $T_2$, and two unitarity constraints, each at one spin and one energy.
Let $f_{j,k}$ be the projection \eqref{eq:Srow} of $T_k$ on the partial wave of constraint $j$, real for simplicity.
These numbers form the matrix of constraint rows,
\begin{equation}
A\;=\;\begin{pmatrix} f_{1,1} & f_{1,2}\\ f_{2,1} & f_{2,2}\end{pmatrix}\;=\;\begin{pmatrix} a_1 & a_2\end{pmatrix}\;=\;\begin{pmatrix} 1 & 1\\ 0 & \epsilon\end{pmatrix}\,,\qquad \epsilon=10^{-10}\,,
\label{eq:toyA}
\end{equation}
whose column $a_k$ holds the two projections of the basis function $T_k$.
The two partial waves are then $f\cdot \alpha=A\,\alpha=\alpha_1a_1+\alpha_2a_2$.
The two columns are nearly parallel, and the partial waves take the values $(0,1)$ only for $\alpha=(-10^{10},10^{10})$:
\begin{equation}
(0,1)\;=\;-10^{10}\,(1,0)\;+\;10^{10}\,(1,10^{-10})\,,
\label{eq:toy}
\end{equation}
a small difference of two terms of size $10^{10}$, as Figure~\ref{fig:toy} shows.
Ten digits of each coefficient are spent before the first digit of the partial wave appears: of the 16 digits of machine arithmetic, six are left.
An interior-point method pays this at every iteration, since each one evaluates the constraints at its current $\alpha$.

The solution is to change the unknowns.
Since the constraints depend on $\alpha$ only through $A\,\alpha$, we are free to use linear combinations of the $\alpha_k$ as new unknowns.
Write $A=Q\,R$ as in \eqref{eq:QR}, with orthonormal columns in $Q$ and $R$ triangular, and take $\tilde \alpha=R\,\alpha$: then $A\,\alpha=Q\,\tilde \alpha$.\footnote{The textbook way to compute it is the Gram--Schmidt procedure: the columns of $A$ are made orthonormal one after the other, each by subtracting its components along the previous ones, and $R$ collects the coefficients. It must be done in an arithmetic with more digits than the cancellation takes. \texttt{scone} has a faster route, with exact products of integer matrices, and falls back on Gram--Schmidt when that route does not apply (see Appendix~\ref{sec:covdetails}).}
In the example above, $A$ is already triangular, so that $Q$ is the identity and $R=A$:
\begin{equation}
\tilde \alpha\;=\;R\,\alpha\;=\;\begin{pmatrix}\alpha_1+\alpha_2\\ \epsilon\,\alpha_2\end{pmatrix}\,.
\end{equation}
In this example the new unknowns are the partial waves themselves.
The huge coefficients $\alpha=(-10^{10},10^{10})$ become $\tilde \alpha=(0,1)$, of order one, and evaluating the constraints, $Q\,\tilde \alpha=\tilde \alpha$, subtracts nothing.
The cancellation has not disappeared, but it is now confined to $R$, which is used only twice: once at the start, and once at the end to recover $\alpha=R^{-1}\tilde \alpha$.

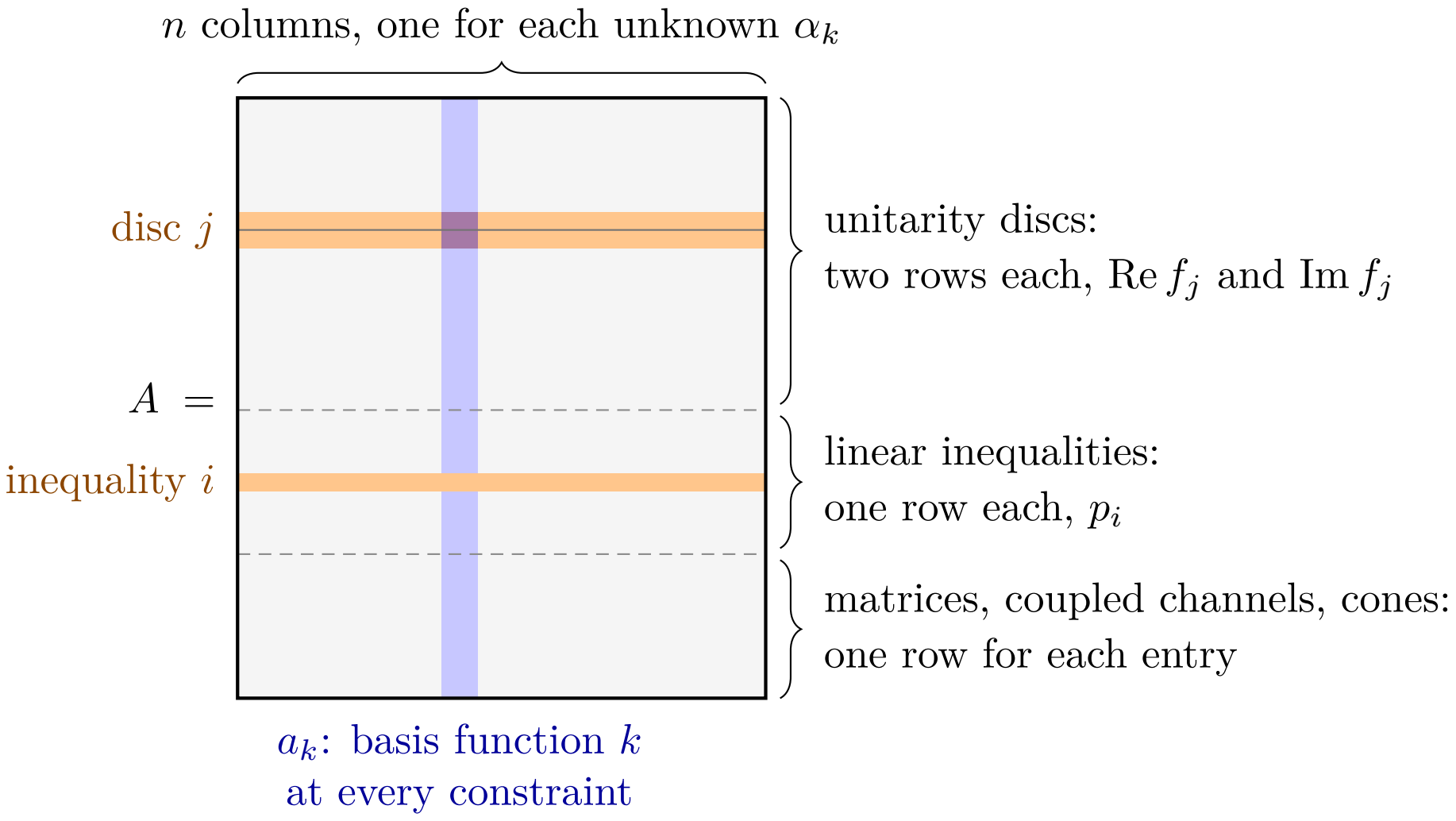
\begin{figure}[t!]
\centering
\begin{tikzpicture}[font=\small, >=Stealth]
  \fill[black!4] (0,0) rectangle (4.4,5);
  \fill[blue!22] (1.7,0) rectangle (2.0,5);                 %
  \fill[orange!45] (0,3.75) rectangle (4.4,4.05);            %
  \fill[orange!45] (0,1.72) rectangle (4.4,1.87);            %
  \fill[blue!50!orange!70] (1.7,3.75) rectangle (2.0,4.05);
  \draw[black!55, thin] (0,3.90) -- (4.4,3.90);
  \draw[black!45, densely dashed] (0,2.4) -- (4.4,2.4);
  \draw[black!45, densely dashed] (0,1.2) -- (4.4,1.2);
  \draw[thick] (0,0) rectangle (4.4,5);
  \node at (-0.55,2.5) {$A\;=$};
  \draw[decorate, decoration={brace, amplitude=5pt}] (0,5.12) -- (4.4,5.12);
  \node[anchor=south, align=center] at (2.2,5.3) {$n$ columns, one for each unknown $\alpha_k$};
  \node[anchor=north, blue!60!black, align=center] at (1.85,-0.08) {$a_k$: basis function $k$\\[-1pt] at every constraint};
  \draw[decorate, decoration={brace, amplitude=5pt}] (4.52,5) -- (4.52,2.45);
  \node[anchor=west, align=left] at (4.75,3.72) {unitarity discs:\\ two rows each, $\mathrm{Re}\,f_j$ and $\mathrm{Im}\,f_j$};
  \draw[decorate, decoration={brace, amplitude=5pt}] (4.52,2.35) -- (4.52,1.25);
  \node[anchor=west, align=left] at (4.75,1.8) {linear inequalities:\\ one row each, $p_i$};
  \draw[decorate, decoration={brace, amplitude=5pt}] (4.52,1.15) -- (4.52,0);
  \node[anchor=west, align=left] at (4.75,0.575) {matrices, coupled channels, cones:\\ one row for each entry};
  \node[anchor=east, orange!55!black] at (-0.05,3.90) {disc $j$};
  \node[anchor=east, orange!55!black] at (-0.05,1.795) {inequality $i$};
\end{tikzpicture}
\caption{The matrix $A$ of constraint rows, with $m$ rows and $n$ columns. Each constraint contributes the few real rows through which it depends on the unknowns: a unitarity disc the real and imaginary parts of its row $f_j$, a linear inequality its row $p_i$, any other kind one row for each entry of its small matrix. A constraint sees $\alpha$ only through the products of its rows with $\alpha$, that is through $A\,\alpha$. Column $k$ holds the values of basis function $k$ at every constraint; the change of variables $A=Q\,R$ orthogonalizes these columns.}
\label{fig:matrixA}
\end{figure}

In the example the trouble came from two columns of $A$ that were nearly parallel.
In a real problem the situation is the same, only worse.
The matrix $A$ has one column for each basis function of the ansatz and a few rows for each constraint, as drawn in Figure~\ref{fig:matrixA}: the column $a_k$ lists the values that the basis function $k$ takes on all the constraints.
Since the basis functions of the $\rho$-series are nearly linearly dependent~\cite{Paulos:2017fhb}, every column is almost a combination of the columns before it.

The QR factorization measures by how much.
It goes through the columns one at a time and removes from $a_k$ its components along the previous columns; the length of what is left is the diagonal entry $R_{kk}$.
When a column is almost a combination of the previous ones, $R_{kk}$ is much smaller than the length $|a_k|$ of the column itself.
We call the largest of these ratios, $\max_k|a_k|/R_{kk}$, the \emph{cancellation depth} of the problem: it is the factor by which the terms of the ansatz cancel, and its logarithm is the number of digits that are lost.
In the example $|a_2|\simeq1$ and $R_{22}=\epsilon$, so the depth is $10^{10}$.
For the single scalar it grows from $10^{32}$ at $N=8$ to $10^{66}$ at $N=20$.

The first stage of a run applies this cure to the whole problem: it computes the factorization \eqref{eq:QR} of $A$, with $m$ rows and $n$ columns, at 768 bits (Appendix~\ref{sec:covdetails}).
The 768 bits are a default that we chose, well above the largest depth that we met, 218 bits for the single scalar at $N=20$; the option \texttt{-{}-prec} changes it, and the certificate and the final check of stage~3 use the same precision.
This stage must come first, and in high precision, since it has to resolve the digits that cancel; it is affordable because it is done only once: at $N=8$ it takes 0.2\,s of the 2.18\,s of a run.
Each constraint is also rescaled once, in the new unknowns: its small matrix $s_j$ is replaced by $D_j\,s_j\,D_j$, with $D_j$ diagonal and positive, chosen so that every diagonal entry of $s_j$ has size one, meaning that the larger of its constant and of the length of its row is one.
This does not change the constraint, and it gives one factor to each row and column of the matrix, not one factor to the whole constraint as in~\cite{Ferretti:2026iij}.

\subsection{Stage 2: the iterations, in double-double}\label{sec:iteration}

The second stage runs the iterations of Section~\ref{sec:ipm} in the new variables.
Since $A\,\alpha=Q\,\tilde \alpha$ and $b\cdot \alpha=\tilde b\cdot \tilde \alpha$ with $\tilde b=(R^{-1})^{T}b$, the problem has the same form as before,
\begin{equation}
\text{maximize}\quad \tilde b\cdot \tilde \alpha\qquad\text{with slacks}\quad s=c+Q\,\tilde \alpha\,,
\end{equation}
with $Q$ in place of $A$.
To lighten the notation we drop the tildes: from here on $\alpha$, $A$ and $b$ stand for $\tilde \alpha$, $Q$ and $\tilde b$.

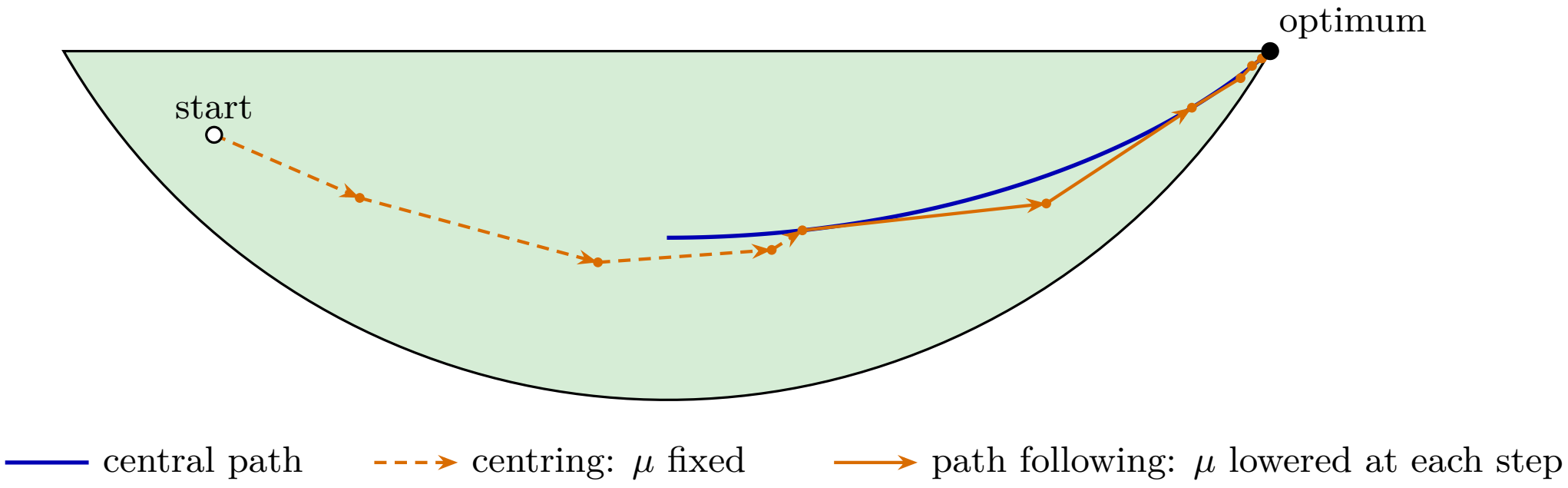
\begin{figure}[t!]
\centering
\begin{tikzpicture}[x=6cm,y=6cm,font=\footnotesize,>={Stealth[length=1.7mm]}]
  \colorlet{cpath}{blue!70!black}
  \colorlet{crun}{orange!85!black}
  \begin{scope}
    \clip (-1.1,-0.2) rectangle (1.1,0.5);
    \fill[green!55!black!16] (0,1) circle[radius=1];
  \end{scope}
  \draw[black,line width=0.6pt] ({-sqrt(3)/2},0.5) arc[start angle=210,end angle=330,radius=1] -- cycle;
  \draw[cpath,line width=1pt] plot file {central-path.dat};
  \draw[->,crun,line width=0.8pt,densely dashed] (-0.65,0.38) -- (-0.4409,0.2895);
  \draw[->,crun,line width=0.8pt,densely dashed] (-0.4409,0.2895) -- (-0.0990,0.1971);
  \draw[->,crun,line width=0.8pt,densely dashed] (-0.0990,0.1971) -- (0.1505,0.2149);
  \draw[->,crun,line width=0.8pt,densely dashed] (0.1505,0.2149) -- (0.1945,0.2430);
  \draw[->,crun,line width=0.8pt] (0.1945,0.2430) -- (0.5447,0.2815);
  \draw[->,crun,line width=0.8pt] (0.5447,0.2815) -- (0.7537,0.4189);
  \draw[crun,line width=0.8pt] (0.7537,0.4189) -- (0.8236,0.4613) -- (0.8400,0.4789) -- (0.8543,0.4896);
  \foreach \p in {(-0.4409,0.2895),(-0.0990,0.1971),(0.1505,0.2149),(0.1945,0.2430),(0.5447,0.2815),(0.7537,0.4189),(0.8236,0.4613),(0.8400,0.4789),(0.8543,0.4896)}
    \fill[crun] \p circle[radius=1.2pt];
  \draw[black,fill=white,line width=0.6pt] (-0.65,0.38) circle[radius=1.9pt];
  \node[anchor=south,inner sep=3pt] at (-0.65,0.385) {start};
  \fill[black] ({sqrt(3)/2},0.5) circle[radius=2.2pt];
  \node[anchor=south west,inner sep=2pt] at ({sqrt(3)/2},0.505) {optimum};
  \draw[cpath,line width=1pt] (-0.95,-0.09) -- (-0.83,-0.09) node[right,black,inner sep=3pt] {central path};
  \draw[->,crun,line width=0.8pt,densely dashed] (-0.42,-0.09) -- (-0.30,-0.09) node[right,black,inner sep=3pt] {centring: $\mu$ fixed};
  \draw[->,crun,line width=0.8pt] (0.24,-0.09) -- (0.36,-0.09) node[right,black,inner sep=3pt] {path following: $\mu$ lowered at each step};
\end{tikzpicture}
\caption{The two phases of the iterations, on the example of Figure~\ref{fig:central-path}. From a starting point away from the central path (open dot), Newton steps at a fixed $\mu$ reach the path (dashed): the centring. Then each step lowers $\mu$, here by a factor of three, and moves once towards the new maximum (solid): the points stay near the path and end at the optimum. The steps are those of a plain Newton iteration on \eqref{eq:barrier-example}.}
\label{fig:newton}
\end{figure}

\paragraph{Where to start: the centring.}
The iterations need a point of the central path to start from.
In Figure~\ref{fig:central-path} the natural one is the middle of the region, where the path begins at large $\mu$: the maximum of the barrier alone, $\sum_j\log\det s_j$.
A bootstrap region often has no middle, because it is unbounded: there are directions along which one can move forever without leaving it.
Moving along such a direction the slacks only grow, and the barrier with them: it has no maximum.
The objective, however, cures this problem.
If the optimum is finite, the objective must decrease along every such direction, and it decreases linearly with the distance, while the barrier grows only like its logarithm.
Far away the linear fall wins, so that at any finite $\mu$ the function $\mathcal{O}_\mu$ has a maximum at a finite point, even when the barrier alone has none.
The stage therefore begins by choosing a value of $\mu$ and finding that maximum, before $\mu$ is lowered at all: this is the \emph{centring}.
It starts from a point that need not be allowed and makes the Newton steps \eqref{eq:newton} with $\mu$ held fixed, until the point is on the central path.
After that, the iterations lower $\mu$ and follow the path.
Figure~\ref{fig:newton} shows the two phases on the example of Section~\ref{sec:ipm}.

\paragraph{The arithmetic.}
Almost every iteration runs in \emph{double-double} arithmetic.
A machine number, a `double', holds about 16 digits.\footnote{Computers handle two sizes of number in hardware: the `float', of 32 bits and about 7 digits, and the `double', of 64 bits and about 16 digits. Double-double is the next step, still made of hardware operations and several times slower than doubles. Beyond it comes multiple precision, with as many digits as one asks for and every operation done by a software library, which is far slower: it is what SDPB uses.}
A double-double is a pair of doubles: the first is the number rounded to 16 digits, and the second is the rounding error of the first, that is, the next 16 digits.
The pair holds about 32 digits, and its sums and products are a handful of ordinary machine operations~\cite{Dekker1971}.
These digits are sufficient because the change of variables has removed the cancellations of the ansatz.

The cost of an iteration is its Newton step: the $n$ linear equations \eqref{eq:newton} for $\Delta \alpha$, with its matrix $A^{T}KA$.
Forming this product takes $m\,n^2/2$ multiplications, at every iteration.
\texttt{scone} makes it in double-double; SDPB makes a product of the same kind in multiple precision.

\paragraph{When double-double runs out.}\label{sec:ladder}
The change of variables removes the cancellations of the ansatz, not those of the iteration itself.
As $\mu$ decreases, the eigenvalues of $A^{T}KA$ spread over more and more digits, and 32 digits may no longer be enough.
Two remedies take over, each only when needed (Appendix~\ref{sec:ladderdetails}).

The first is a different way of solving \eqref{eq:newton}.
Normally \texttt{scone} forms the matrix $A^{T}KA$ and factorizes it as $L\,L^{T}$, with $L$ triangular.
But this matrix is a square,
\begin{equation}
A^{T}KA\;=\;\big(K^{1/2}A\big)^{T}\big(K^{1/2}A\big)\,,
\end{equation}
so that its eigenvalues spread over twice as many digits as those of $K^{1/2}A$.
When the solver judges the spread too large, from the pivots of $L$, it does not form the product: it orthogonalizes the columns of $K^{1/2}A$, as in \eqref{eq:QR}, and the triangular factor that this gives is $L^{T}$.
We call this a \emph{factorization through an orthogonalization}; it loses half as many digits and costs twice as many multiplications.
The criterion of the switch is a choice of ours, and it is cautious.
In the two-particle problems it switches already during the centring, before $\mu$ is lowered at all, and keeps the orthogonalization for the rest of the run; a criterion that first scales $A^{T}KA$ to unit diagonal would not switch at all.

The second remedy is more digits.
Rounding leaves a residual in the second condition of \eqref{eq:path}, $r=A^{T}x+b\neq0$, which each step should reduce.
When the steps stop reducing it, double-double is exhausted, and the solver continues at a higher precision, first 192 bits and higher again if needed: we call this sequence of precisions the \emph{ladder}.
In this way the cost of the extra digits is paid only near the end of a run.
In the problems of Table~\ref{tab:families} the ladder was needed once, for the larger supergravity file; in all the others every iteration runs in double-double.

\subsection{Stage 3: the certificate and the final check, in high precision}\label{sec:stop}

The iterations stop at a point $\alpha$ inside the allowed region, close to the optimum but not on it.
To quantify how close, we use the bracket \eqref{eq:bracket}: the optimum lies between $b\cdot \alpha$ and $b\cdot \alpha+x\cdot s$, which we call the \emph{upper end}.
The run stops when the relative width of the bracket, the \emph{gap}, is below the value chosen by the user, $10^{-12}$ by default.

In exact arithmetic this would be the end of the story.
In a numerical computation the bracket can fail for two reasons.
The point $\alpha$ may violate some constraint by an amount below the tolerance of the solver.
And the multipliers satisfy $A^{T}x+b=0$ only up to rounding errors, while \eqref{eq:bracket} assumes that they satisfy it exactly (see Appendix~\ref{sec:stopfail}).
We deal with both in a last stage, in high precision: a \emph{certificate} for the upper end, and a \emph{final check} that the point is allowed.

\paragraph{The certificate.}
We denote by $\bar x$ the multipliers that the solver returns, and by $\bar r=A^{T}\bar x+b$ the small vector by which they fail to satisfy their equation: it is the residual $r$ of Section~\ref{sec:iteration}, evaluated on $\bar x$.
We now show that the bracket survives, slightly enlarged, as long as $\bar r$ is small enough.

Consider first the simplest example: maximize $\alpha$ subject to $1-\alpha\ge0$.
Then $s=1-\alpha$, the equation for the multiplier is $1-x=0$, and $\bar r=1-\bar x$.
For any two allowed points $\alpha$ and $\alpha'$ we have $\alpha'-\alpha=s-s'$ and $\bar x+\bar r=1$, hence
\begin{equation}
\alpha'-\alpha\;=\;(\bar x+\bar r)\,(s-s')\;\le\;(\bar x+|\bar r|)\,s-(\bar x-|\bar r|)\,s'\,,
\end{equation}
where we used $s\ge0$ and $s'\ge0$.
If $|\bar r|\le\bar x$ the last term is negative or zero, and we get
\begin{equation}
\alpha'\;\le\;\alpha+(1+\eta)\,\bar x\,s\,,\qquad \eta=\frac{|\bar r|}{\bar x}\le1\,.
\end{equation}
This is the bracket again, with $\bar x\,s$ replaced by $(1+\eta)\,\bar x\,s$.

In the general case the statement is the same, with $\eta$ defined as follows.
Let $\lambda>0$ be the smallest eigenvalue of the matrices $\bar x_j$, and $\sigma>0$ the smallest singular value of $A$, which is of order one after the change of variables.
Then
\begin{problembox}{The certificate}
\begin{equation}
\eta=\frac{|\bar r|}{\sigma\,\lambda}\le1
\qquad\Longrightarrow\qquad
b\cdot \alpha'\,\le\,b\cdot \alpha+(1+\eta)\,\bar x\cdot s\quad\text{for every allowed }\alpha'\,.
\label{eq:certificate}
\end{equation}
\end{problembox}
We prove it in Appendix~\ref{sec:certproof}; similar bounds, verified after the solve, were introduced in~\cite{Jansson2004,JanssonChaykinKeil2007,HaerterJanssonLange2012}.
We call \emph{certificate} a set of multipliers with $\eta\le1$.
In \texttt{scone} a problem is declared solved only if $\eta\le\tfrac12$ and the upper end, the right-hand side of \eqref{eq:certificate}, is within the gap.

To make sure that rounding does not spoil the certificate itself, we evaluate $\bar r$, $\lambda$, $\sigma$ and $\bar x\cdot s$ at 768 bits, keeping track of the rounding errors (Appendix~\ref{sec:certcode}).
When we say \emph{certified} in this paper, we mean that \eqref{eq:certificate} holds in this sense, for the constraints listed in the input file.
It is not a proof in exact rational arithmetic, as in~\cite{Reehorst:2026vqe}, and it does not say anything about the energies between the sampled ones.

\paragraph{The final check.}
The certificate requires $\alpha$ to be allowed.
To verify it, we read the input file again at the same precision and evaluate each constraint, in its original form, at $\alpha=R^{-1}\tilde \alpha$, requiring that it holds by more than the rounding error of the evaluation.

If both checks pass, the run ends with the verdict \emph{`optimal, certified'} and prints the bracket; if no certificate is found, it ends as \emph{not solved} (Appendix~\ref{sec:certlimits}).
Note that what is certified is the value of the bound, not the digits of $\alpha$: these can be improved by asking for a smaller gap (Appendix~\ref{sec:outfolder}).

\section{Benchmarks}\label{sec:benchmarks}

In this section we report how long \texttt{scone} takes and where the time goes.
Before that, a word on the correctness of its answers.
In every run timed here \texttt{scone} passed its two final checks, the certificate and the final check of Section~\ref{sec:stop}, and its result agrees with a reference value, SDPB's optimum on the same file wherever there is one, to the accuracy asked of both (Table~\ref{tab:agreement-families}).
We also ran \texttt{scone} on small problems whose answer is known exactly, and on problems designed to make a solver stop at a wrong answer; Appendix~\ref{sec:validation} reports these tests.

\subsection{How we compare the two solvers}\label{sec:protocol}
We give each problem to both solvers and take the ratio of the two running times, the time of SDPB divided by that of \texttt{scone}.
For the ratio to mean something the two must do the same work.
They receive the same constraints, run on nodes of one type, with two AMD EPYC 7543 processors and 64 cores, and are asked for the same accuracy; each is timed from the start of its command to its exit, reading and writing included.
The two solvers run in separate jobs, and each job reserves a whole node.

SDPB runs at its \emph{fastest setting} for each problem: its precision, its starting point and, for the pions, its input are the best that we found.\footnote{For supergravity two choices that would make SDPB somewhat faster are left out, the cut of the input before its conversion and SDPB's default error thresholds: with either one the ratios of Table~\ref{tab:families} would be 16 and 11 to 12, not 17 and 13.}
\texttt{scone} runs with its default options, except the gap.

Running times fluctuate, so we repeat the runs.
A time of \texttt{scone} is the median of three runs; a time of SDPB is its conversion plus the median of three to six solves (one solve for the smaller supergravity file).
The version of SDPB is \texttt{3.0.0-90-g72ad4d8b}.

\subsection{The five families}\label{sec:benchsummary}

The 24 problems of Table~\ref{tab:families} belong to five families, which differ in their physics and in the kind of constraint that they need.
We describe each in turn.

\paragraph{One massive scalar.}\label{sec:scalarbench}
The first family is the example \eqref{eq:instance}: one massive scalar in four dimensions.
Its amplitude is expanded in the variables
\begin{equation}
\rho(s)\;=\;\frac{\sqrt{4m^2-s_0}-\sqrt{4m^2-s}}{\sqrt{4m^2-s_0}+\sqrt{4m^2-s}}\,,
\label{eq:rho}
\end{equation}
which map the cut plane of each Mandelstam invariant to the unit disc~\cite{Paulos:2017fhb}; the ansatz of~\cite{EliasMiro:2026utl} is, schematically, a sum of expansions of the form \eqref{eq:rho-ansatz} around several centres $s_0$.
We minimize the value of the amplitude at the crossing symmetric point,
\begin{equation}
c_0\;=\;\frac{1}{32\pi}\,T\big(\tfrac43m^2,\tfrac43m^2,\tfrac43m^2\big)\,,
\end{equation}
at seven truncation orders, $N=8$ to $20$.
The minimum that the ansatz reaches decreases with the order, from $-5.11$ at $N=8$ to $-7.06$ at $N=20$ (Table~\ref{tab:agreement}).
Its cancellations are the deepest, yet the change of variables stays a small part of the run.

\begin{figure}[t!]
\centering
\begin{tikzpicture}[x=8cm,y=0.62cm,font=\footnotesize,>={Stealth[length=1.7mm]}]
  \colorlet{cprimal}{blue!70!black}
  \colorlet{cdual}{orange!85!black}
  \fill[green!55!black!16] (1.70,-8.091) rectangle (3.00,-7.063);
  \node[green!35!black,anchor=west] at (1.72,-7.58) {$\min c_0$ lies here};
  \draw[->,black!70] (1.70,-14) -- (3.04,-14) node[right] {unknowns};
  \draw[->,black!70] (1.70,-14) -- (1.70,-3.6) node[above] {$c_0$};
  \foreach \n/\x in {100/2.0,200/2.301,400/2.602,800/2.903}
    \draw[black!70] (\x,-14) -- (\x,-14.2) node[below] {\n};
  \foreach \y in {-14,-12,-10,-8,-6,-4}
    \draw[black!70] (1.70,\y) -- (1.69,\y) node[left] {$\y$};
  \draw[cprimal,line width=0.8pt] (2.117,-5.114) -- (2.312,-5.905) -- (2.470,-6.415) -- (2.603,-6.720) -- (2.719,-6.894) -- (2.820,-6.982) -- (2.911,-7.063);
  \foreach \p in {(2.117,-5.114),(2.312,-5.905),(2.470,-6.415),(2.603,-6.720),(2.719,-6.894),(2.820,-6.982),(2.911,-7.063)}
    \fill[cprimal] \p circle[radius=1.6pt];
  \node[cprimal,anchor=south west,inner sep=2pt] at (2.117,-5.114) {$N=8$};
  \node[cprimal,anchor=south west,inner sep=2pt] at (2.911,-7.0) {$N=20$};
  \node[cprimal,anchor=west] at (2.50,-5.3) {single scalar: the ansatz, from above};
  \draw[cdual,line width=0.8pt] (1.785,-13.116) -- (1.813,-9.723) -- (2.093,-8.810) -- (2.380,-8.091);
  \foreach \p in {(1.785,-13.116),(1.813,-9.723),(2.093,-8.810),(2.380,-8.091)}
    \fill[cdual] \p +(-1.5pt,-1.5pt) rectangle +(1.5pt,1.5pt);
  \node[cdual,anchor=west,inner sep=3pt] at (1.785,-13.116) {$(0,0)$};
  \node[cdual,anchor=north west,inner sep=2pt] at (2.380,-8.15) {$(6,3)$};
  \node[cdual,anchor=west] at (2.15,-10.6) {dual bound, from below};
\end{tikzpicture}
\caption{The two families that bound the coupling $c_0$, against the number of their unknowns. Blue: the lowest $c_0$ that the ansatz of the single scalar reaches, at the truncation orders $N=8$ to $20$; an ansatz can only overestimate the minimum. Orange: the dual bound, at its four sizes; it can only underestimate it. The minimum of $c_0$ lies in the green band between the two, $-8.09\le\min c_0\le-7.06$, which narrows as either problem grows.\protect\footnotemark}
\label{fig:czero}
\end{figure}
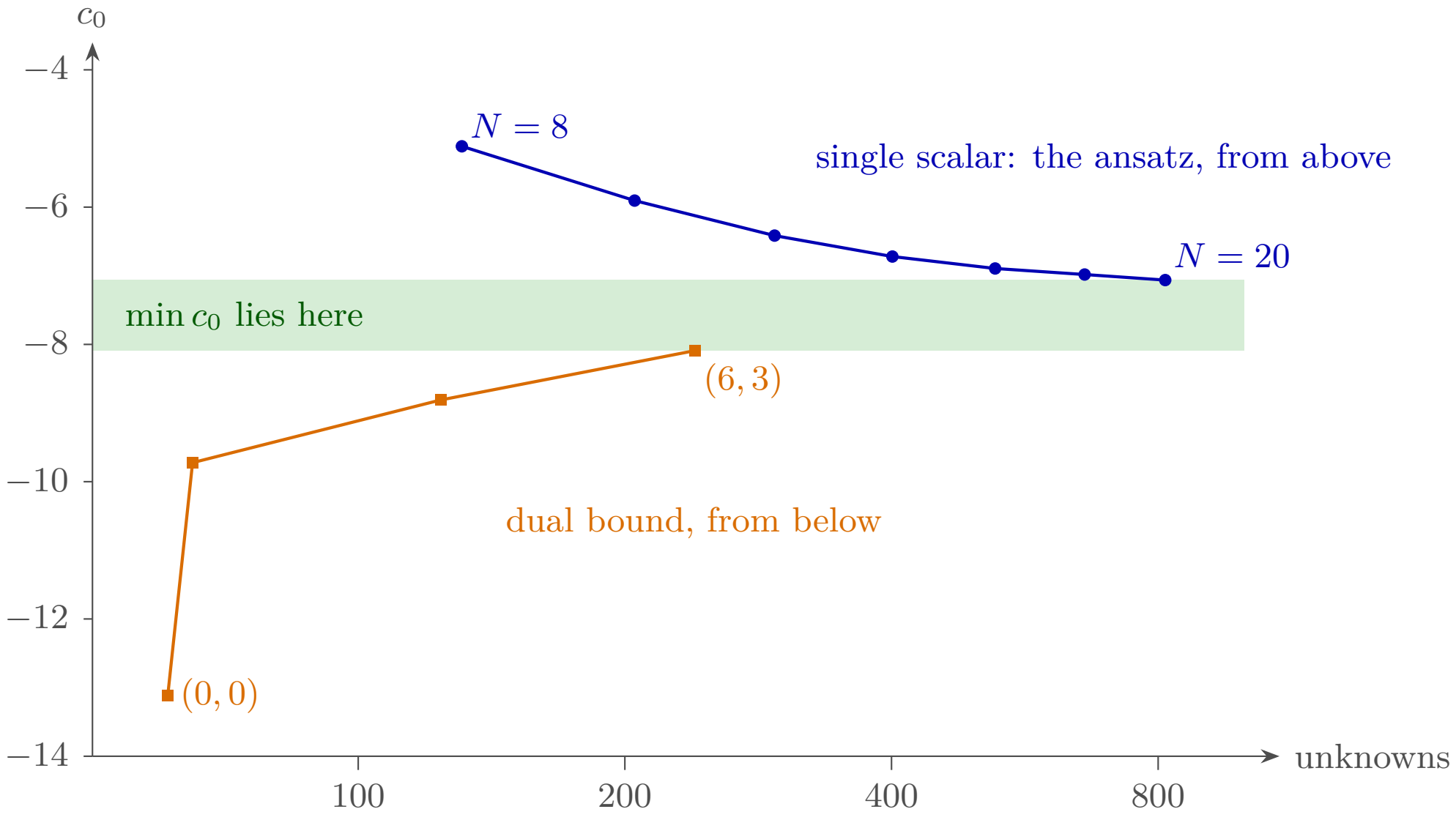
\footnotetext{The band narrows but does not close: the dual problem that we solve is not the dual of this primal problem.}

\paragraph{The dual bound.}\label{sec:dualbench}
The second family is a \emph{dual} problem: its unknowns are coefficients of Lagrange multipliers, not of an amplitude, and $b\cdot \alpha$ bounds the same coupling $c_0$ from below~\cite{Guerrieri:2021tak}.
Its sizes are labelled by the highest even and odd spin of the dual variables.
The bound rises with the size, from $c_0\ge-13.1$ at $(0,0)$ to $c_0\ge-8.09$ at $(6,3)$.
The two families thus bound one number from its two sides, as Figure~\ref{fig:czero} shows: an ansatz can only overestimate the minimum, a dual bound can only underestimate it, and
\begin{equation}
-8.09\;\le\;\min c_0\;\le\;-7.06\,.
\end{equation}
At the largest size, $(6,3)$, the ratio to SDPB drops below 10; Section~\ref{sec:gain} says why.

\paragraph{Massless pions.}\label{sec:pionbench}
The third family is the problem of the introduction: the scattering of massless pions.
At low energy their amplitude is fixed by the pion decay constant $f_\pi$ up to two coefficients,
\begin{equation}
A(s|t,u)\;=\;\frac{s}{f_\pi^2}+\frac{1}{f_\pi^4}\Big[g_2\,s^2+g_2^\prime\,(t^2+u^2)+\text{logarithms}\Big]+\dots\,,
\label{eq:pion-lowenergy}
\end{equation}
where the logarithms come from one loop and have no free coefficient~\cite{Guerrieri:2020bto}.\footnote{In~\cite{Guerrieri:2020bto} $g_2$ and $g_2^\prime$ are called $\alpha$ and $\beta$.}
The ansatz is a series in $\rho(s)$, $\rho(t)$ and $\rho(u)$ truncated at order $N$, with $\rho(s)=(1-\sqrt{-s})/(1+\sqrt{-s})$, plus additional terms that reproduce this expansion at low energy~\cite{Guerrieri:2020bto}.
We compute the minimum of $g_2^\prime$ at a fixed value of $g_2$: one point of the boundary of the allowed region in figure~3(c) of~\cite{Guerrieri:2020bto}.
Both solvers return the objective of 2020.\footnote{As written in 2020 the files need 448 bits in SDPB, not because of cancellations, which are small here, but because an equality stated as two opposite inequalities leaves the allowed region without interior~\cite{Reehorst:2026xnt}. With the equalities eliminated and every constraint rescaled, its \emph{best input}, SDPB converges at 192 bits; the ratios of Table~\ref{tab:families} are taken against that input.}

\paragraph{Two particles in two dimensions.}\label{sec:ztwobench}
The fourth family has coupled channels: in two dimensions two particles of masses $m_1$ and $m_2$, one odd and one even under a $\mathbb{Z}_2$ symmetry, scatter through five coupled amplitudes~\cite{Homrich:2019cbt}.
We maximize the cubic coupling $g_{112}^2$ of two odd particles to the even one, which is the residue of the pole of the amplitudes at $s=m_1^2$, at fixed $g_{222}/g_{112}=-1$ and $m_2/m_1=107/100$.
Unitarity bounds the largest singular value of a $2\times2$ matrix of amplitudes, and requires a $3\times3$ Hermitian matrix to be positive semidefinite.
In this family the ratio to SDPB falls as the grid grows, and drops below 10 at the two larger sizes; Section~\ref{sec:gain} says why.

\paragraph{Ten-dimensional supergravity.}\label{sec:sugrabench}
The fifth family comes from work in progress on the supergravity bootstrap in ten dimensions~\cite{HaringArmanini:toappear}, in the setup of~\cite{Guerrieri:2021ivu,Guerrieri:2022sod}.
With maximal supersymmetry the scattering of two gravitons is described by one function, $T(s,t,u)=8\pi G_N\,s^4\,A(s,t,u)$, and the ansatz is, schematically,
\begin{equation}
A(s,t,u)\;=\;\frac{1}{s\,t\,u}+\prod_{x=s,t,u}\big(1+\rho(x)\big)^2\sum_{a+b+c\le N}\alpha_{abc}\,\rho(s)^a\rho(t)^b\rho(u)^c\,,\qquad \rho(x)=\frac{\sqrt{s_0}-\sqrt{-x}}{\sqrt{s_0}+\sqrt{-x}}\,.
\label{eq:sugra-ansatz}
\end{equation}
The first term is supergravity, and the series is its ultraviolet completion.
At low energy $A=1/(s\,t\,u)+g_0\,\ell_P^6+\dots$, with $\ell_P$ the Planck length: the constant $g_0$ is the leading coefficient that supergravity does not fix, that of the $R^4$ term of the effective action, and the problem is to minimize it.\footnote{In~\cite{Guerrieri:2021ivu,Guerrieri:2022sod} $g_0$ is called $\alpha$.}
Besides discs and linear inequalities the files require 326 matrices of size $5\times5$ to be positive semidefinite; we quote sizes and times only.

\subsection{Where the gain comes from}\label{sec:gain}

In every problem of Table~\ref{tab:families} \texttt{scone} is the faster of the two.
We attribute most of the gain to the arithmetic of the iterations.
Two families suggest it.
On the three smaller dual problems little cancels, and SDPB itself converges at 128 bits, close to the 106 of double-double; yet \texttt{scone} is 20 to 23 times faster.
On the pions, with its best input, SDPB needs 192 bits, and \texttt{scone} is still 11 to 12 times faster.
And the gain is made within each iteration: one iteration of SDPB costs 27 to 35 times one of \texttt{scone} on the single scalar, and 16 to 21 times on the pions.\footnote{This is an inference, not a measurement: the two programs differ in more than their arithmetic, and what we compare are their total times. The direct test is to give SDPB the problem in the new variables and run it at low precision, which we have not done.}

Table~\ref{tab:timesplit} splits the run of \texttt{scone} on the largest problem of each family.
The iterations take most of the time.
The change of variables is a large part only where it falls back on the slower Gram--Schmidt procedure (Appendix~\ref{sec:covdetails}), for the largest dual problem and for supergravity.

\begin{table}[t!]
\centering
\small
\renewcommand{\arraystretch}{1.15}
\begin{tabular*}{\linewidth}{@{}l@{\extracolsep{\fill}}rrrrrrr@{}}
\toprule
 & & \multicolumn{5}{c}{time of \texttt{scone} (s)} & \\
\cmidrule(lr){3-7}
problem & unknowns & reading & variables & iterations & checks & total & ratio \\
\midrule
single scalar, $N=20$ & 815
 & 4.8 & 2.7 & 14.18 & 3.58 & 26.5 & 23 \\
dual bound, $(6,3)$ & 240
 & 2.8 & 5.2 & 6.60 & 1.00 & 16.4 & 6.6 \\
pions, $N=23$ & 434
 & 12.3 & 1.9 & 27.08 & 5.68 & 48.1 & 11 \\
two particles, $M=256$ & 1278
 & 13.3 & 25.2 & 123.45 & 9.94 & 174.2 & 4.5 \\
supergravity, larger file & 277
 & 10.1 & 16.0 & 14.50 & 6.82 & 49.0 & 13 \\
\bottomrule
\end{tabular*}
\caption{Where the time of \texttt{scone} goes on the largest problem of each family, on 64 cores, with default options except the gap. `Variables' is the change of variables of stage~1, `iterations' includes the certificate, and `checks' is the final check; the total is slightly more than the sum of the parts. Ratio: the time of SDPB over that of \texttt{scone}. Supergravity is read here from SDPB's matrix file.}
\label{tab:timesplit}
\end{table}

The ratio to SDPB is below 10 on three problems: two particles in $1+1$ dimensions at the two larger sizes, and the largest dual problem.
There the solver switches its factorizations to an orthogonalization, from late in the centring on (Section~\ref{sec:ladder}).
These slower factorizations take 30\% and 53\% of the run for two particles at $M=128$ and $256$, and 29\% for the dual bound at $(6,3)$, where the change of variables falls back on Gram--Schmidt as well.
The switch is more cautious than necessary: it reads the spread of the pivots without scaling the matrix first.
The version that we are developing scales it, and needs no orthogonalization on the two-particle problems.

\subsection{Polynomial constraints: a conformal-bootstrap check}\label{sec:polybench}\label{sec:polynomial}

\texttt{scone} can also be used on problems whose constraints are polynomial in a continuous variable, although we have not tested it extensively on them.
In the conformal bootstrap~\cite{Poland:2018epd}, for example, each constraint is a polynomial in a variable $x\ge0$ that must be non-negative for all $x$, and SDPB takes the polynomials as they are~\cite{Simmons-Duffin:2015qma}.
There are two ways to give such a constraint to \texttt{scone}.

The first is to sample it.
We did this for SDPB's public test problem~\cite{El-Showk:2014dwa,Simmons-Duffin:2015qma} and two variants of it, with 20 and 54 unknowns, and gave the same sampled file to both solvers.
On this file they reach the same optimum, and \texttt{scone} is 8.6 to 31.8 times faster.
This comparison has two limits.
Sampling changes the problem slightly: it asks for positivity at the sample points only, and between them a polynomial may be negative, so the sampled optimum lies above the true one, by $5\times10^{-9}$ to $10^{-3}$, less the denser the samples.
And SDPB does not need to sample: given the polynomials themselves it finds the true optimum, in less time than it takes on the sampled file.

The second way is exact.
A polynomial that is non-negative for $x\ge0$ can be written with two matrices that must be positive semidefinite,
\begin{equation}
p(x)\;=\;q_1(x)^{T}P_1\,q_1(x)+x\,q_2(x)^{T}P_2\,q_2(x)\,,\qquad P_1\succeq0\,,\quad P_2\succeq0\,,
\end{equation}
with $q_1$ and $q_2$ vectors of monomials; this is what SDPB does~\cite{Simmons-Duffin:2015qma}.
\texttt{scone} accepts such matrices and the linear equalities that tie them to the unknowns, but we have not tested it extensively on problems written in this way.

\section{Conclusions and outlook}\label{sec:conclusions}

In this paper we presented \texttt{scone}, a solver designed for the convex optimization problems that arise in the S-matrix bootstrap.
The standard $\rho$-series ansatz is ill-conditioned: its basis functions are nearly linearly dependent, and a solver that works directly with its coefficients needs hundreds of digits.
\texttt{scone} performs a single change of variables in high precision, $\tilde \alpha=R\,\alpha$ with $A=Q\,R$, and then runs the interior-point iterations almost entirely in double-double arithmetic.
On the problems of Table~\ref{tab:families} it reaches the same optimum as SDPB typically 10 to 26 times faster, and each result comes with a certificate.

A faster solver changes the questions that one can ask.
Scans that took days fit in hours: the boundary of an allowed region in several parameters, as for the low-energy coefficients of the pions; systems with many coupled amplitudes; and higher truncation orders, where the convergence of a bound can be seen instead of extrapolated.

So far \texttt{scone} has been tested on problems with of order $10^4$ constraints and $10^3$ unknowns, each constraint being a matrix of size up to 64, and we do not know yet how it scales to larger ones.
It is not yet parallelized with MPI, and it runs on a single node: version~2 is on its way.

All the problems considered here impose unitarity on a grid of energies, and the choice of the grid is a problem in itself: with too few points unitarity is violated in between, with too many the optimization becomes slow.
SLICE~\cite{Haring:SLICE}, an upcoming work by Kelian H\"aring, addresses it with an outer loop that dynamically selects the points at which unitarity is imposed.
It would be interesting to combine the two strategies into an even more efficient algorithm.

Constraints that are polynomial in a continuous variable, such as those of the positivity bounds on effective field theories~\cite{Bellazzini:2020cot,Arkani-Hamed:2020blm,Caron-Huot:2020cmc,Tolley:2020gtv,Sinha:2020win,Caron-Huot:2021rmr,Bern:2021ppb,Chiang:2021ziz,Bellazzini:2021oaj,Albert:2022oes,Fernandez:2022kzi,EliasMiro:2022xaa,Albert:2023jtd,Albert:2023seb,Ma:2023vgc,Berman:2023jys,Guerrieri:2023qbg,Berman:2024wyt}, were only sampled in this paper.
They can also be written exactly in terms of positive semidefinite matrices (Section~\ref{sec:polybench}), which \texttt{scone} accepts but on which it has not been systematically tested; a cone designed for polynomials that are non-negative on a half line or an interval~\cite{PappYildiz2019,CoeyKapelevichVielma2022} would be a natural addition.
In particular, it would be nice to combine \texttt{scone} with the algorithm of~\cite{vanReesWang:toappear}, which is designed for this class of problems.

It is often useful to consider more general convex problems, with quadratic or norm objectives and other convex constraints.
We plan to extend \texttt{scone} to these problems as well.
For instance, the dual problem of He and Kruczenski for the Mandelstam representation~\cite{He:2021eqn} involves a general norm, which would be useful to implement directly.

Version~2 of \texttt{scone} is already in preparation.
It will introduce a restart from a previous solution, as SDPB does~\cite{Go:2019lke}, which is useful when sample points are added dynamically or when following the boundary of an allowed region, and it will distribute a run over several nodes.

We hope that \texttt{scone} will make the numerical S-matrix bootstrap lighter and more accessible, and we welcome problems on which to test it.

\section*{A note on how this work was done}
I have cherished the idea behind this solver for years.
Most of what I know about optimization I learned from the book and the online lectures of Stephen Boyd~\cite{Boyd:2004fnq}.
But following the academic path has meant moving from one continent to another every couple of years, and each move disrupted this research.
With large language models, and with Claude, I could finally do it.

The code of \texttt{scone}, its tests and the benchmark runs of this paper were written and carried out with Claude, the AI model of Anthropic (the versions Claude Fable~5.2 and Claude Opus~5.5), working through Claude Code under my direction.
Drafts of this text were produced in the same way, and then read, cut and rewritten by me.
The idea, the choice of the problems and of the tests, and the responsibility for every statement in this paper and for the code are mine.

\acknowledgments
We thank Kelian H\"aring for many discussions and for collaboration on related work, and Sebastiano Bocchia, Alessandro Georgoudis and Kelian H\"aring for testing the code in our ongoing joint projects.
A.G. is supported by a Royal Society University Research Fellowship, URF/R1/241371.
The calculations of this paper were performed on the Symmetry cluster at Perimeter Institute.

\appendix

\section{Input format and output folder}\label{sec:format}

This appendix is for whoever writes an input file for \texttt{scone} or moves a script from SDPB.

\subsection{The cone file}\label{sec:conefile}\label{sec:example}

A cone file is a text file that states problem \eqref{eq:problem} line by line.
Here is a complete one, for two unknowns:
\begin{quote}
\begin{verbatim}
scone-cone-problem 3
n 2
objective 0 0 1
U 1 0 0 1
L 1.5 0 -1
\end{verbatim}
\end{quote}
The first three lines are the header.
The first names the format, and the \texttt{3} that follows it is the version of the format, which a later release may change.
The second gives the number of unknowns $n$, and the third the objective, written as the numbers $b_0\ b_1\ \dots\ b_n$ of the quantity to maximize, $b_0+b\cdot \alpha$; here it is $\alpha_2$.
Every further line is a constraint, one \emph{record} per constraint, in any order.
The record \texttt{U} is a unitarity disc with $f=(1,i)$, so that $S=1+i\,f\cdot \alpha=(1-\alpha_2)+i\,\alpha_1$.
The record \texttt{L} is the linear inequality $1.5-\alpha_2\ge0$.
With these lines in \texttt{example.cone}, the command \mbox{\texttt{scone -{}-cone example.cone -{}-out result}} ends with the verdict `optimal, certified' and writes the solution and the bracket into the folder \texttt{result}.

In general a file has the layout
\begin{equation*}
\begin{array}{ll}
\texttt{scone-cone-problem 3} & \\
\texttt{n}\ \ n & \\
\texttt{objective}\ \ b_0\ \ b_1\ \dots\ b_n & \\
\text{record} & \text{(one for each constraint, in any order)}\\
\ \vdots &
\end{array}
\end{equation*}
and Table~\ref{tab:records} lists the eight kinds of record.
A record begins with the letter of its kind.
For \texttt{U}, \texttt{D}, \texttt{L}, \texttt{E} and \texttt{Q} the numbers of the constraint follow on the same line.
Wherever a quantity has a constant, it comes first: $c+p\cdot \alpha$ is written $c\ \ p_1\ \dots\ p_n$, in the objective as in every record.
A matrix record, \texttt{P}, \texttt{H} or \texttt{C}, takes one line for its letter and its size, and then one line for each entry of its lower triangle.
By choice, the design handles matrices of size up to 64.
For example, with $n=2$ the four lines on the left state that the matrix on the right has no negative eigenvalue, that is $\alpha_1^2+\alpha_2^2\le1$:
\begin{equation*}
\begin{array}{l}
\texttt{P 2}\\
\texttt{1 1 0}\\
\texttt{0 0 1}\\
\texttt{1 -1 0}
\end{array}
\qquad\Longleftrightarrow\qquad
M=\begin{pmatrix} 1+\alpha_1 & \alpha_2\\ \alpha_2 & 1-\alpha_1\end{pmatrix}\succeq0\,.
\end{equation*}
The three lines after the first are the entries $M_{11}$, $M_{21}$ and $M_{22}$, each as a constant followed by the coefficients of $\alpha_1$ and $\alpha_2$.

\begin{table}[ht!]
\centering
\footnotesize
\begin{tabular}{@{}lll@{}}
\toprule
record & constraint & numbers of the record \\
\midrule
\texttt{U} & $|1+i\,f\cdot \alpha|\le1$ & $\mathrm{Re}\,f_1\;\,\mathrm{Im}\,f_1\;\dots\;\mathrm{Re}\,f_n\;\,\mathrm{Im}\,f_n$ \\
\texttt{D} & $|s_0+s\cdot \alpha|\le\eta$ & $\eta\;\;\,\mathrm{Re}\,s_0\;\,\mathrm{Im}\,s_0\;\dots\;\mathrm{Re}\,s_n\;\,\mathrm{Im}\,s_n$ \\
\texttt{L} & $c+p\cdot \alpha\ge0$ & $c\;\;\,p_1\;\dots\;p_n$ \\
\texttt{E} & $c+p\cdot \alpha=0$ & $c\;\;\,p_1\;\dots\;p_n$ \\
\texttt{Q} & $\tau_0+\tau\cdot \alpha\ge|z_0+z\cdot \alpha|$ & $\tau_0\;\,\tau_1\;\dots\;\tau_n\;\;\,\mathrm{Re}\,z_0\;\,\mathrm{Im}\,z_0\;\dots\;\mathrm{Re}\,z_n\;\,\mathrm{Im}\,z_n$ \\
\midrule
\texttt{P}~$d$ & $M(\alpha)\succeq0$,\; $M$ real symmetric & per entry:\; $c\;\;\,p_1\;\dots\;p_n$ \\
\texttt{H}~$d$ & $M(\alpha)\succeq0$,\; $M$ Hermitian & per entry:\; $\mathrm{Re}\,c\;\,\mathrm{Im}\,c\;\dots\;\mathrm{Re}\,p_n\;\,\mathrm{Im}\,p_n$ \\
\texttt{C}~$k$ & $\sigma_{\max}\big(S(\alpha)\big)\le1$,\; $S$ complex symmetric & per entry:\; as for \texttt{H} \\
\bottomrule
\end{tabular}

\smallskip
{\footnotesize\raggedright The first five take one line; the last three, of size $d$ or $k$, one line for each entry of the lower triangle.\\ $M\succeq0$: no negative eigenvalue; $\sigma_{\max}$: the largest singular value.\par}
\caption{The eight kinds of constraint record of a cone file, with the inequality that each states for the vector $\alpha$ of the $n$ real unknowns.}
\label{tab:records}
\end{table}

In Table~\ref{tab:records}, $f$, $s$ and $z$ are rows of $n$ complex numbers, $p$ and $\tau$ rows of $n$ real numbers; $s_0$ and $z_0$ are complex, and $c$, $\tau_0$ and the radius $\eta>0$ are real.
In a matrix record every entry of the matrix is itself an affine function of the unknowns, $M_{ab}(\alpha)=c_{ab}+p_{ab}\cdot \alpha$, with $c_{ab}$ a number and $p_{ab}$ a row of $n$ numbers, real for \texttt{P} and complex for \texttt{H} and \texttt{C}; the file gives the entries of the lower triangle, and the others follow by symmetry.
A number is a decimal string of any length: an optional sign, digits with an optional point and an optional exponent, as in \texttt{-0.5}, \texttt{3} or \texttt{1.25e-170}.
Between records, empty lines and lines that begin with \texttt{\#} are skipped; anything else is refused with the number of the offending line.

The records are slightly more general than the constraints of \eqref{eq:problem}.
\texttt{U}, \texttt{L}, \texttt{C}, \texttt{P} and \texttt{Q} are its five lines: the unitarity of one partial wave at one energy, a linear condition such as positivity, unitarity with coupled channels, a matrix that must be positive semidefinite, and a second-order cone, as in dual formulations.
The other three are variants of these.
\texttt{D} is a disc with a centre and a radius of its own, of which \texttt{U} is the case $\eta=1$, $s_0=1$, $s=i\,f$: $s_0$ replaces 1 when the amplitude has a fixed term, such as a pole of known residue, and a radius $\eta<1$ allows for a given inelasticity.
\texttt{H} is a matrix block with complex entries, and \texttt{E} is a linear equality, which the solver eliminates as it reads the file (Appendix~\ref{sec:reading}).

\paragraph{How a record enters the solver.}
In the interior-point method of Section~\ref{sec:ipm} every constraint is a small real symmetric matrix $s_j$, its slack, that must have no negative eigenvalue.
Each record gives one such matrix:
\begin{equation*}
\begin{array}{lll}
\texttt{L} & c+p\cdot \alpha & 1\times1\\[3pt]
\texttt{U},\ \texttt{D},\ \texttt{Q} & \begin{pmatrix}\tau+\mathrm{Re}\,z & \mathrm{Im}\,z\\ \mathrm{Im}\,z & \tau-\mathrm{Re}\,z\end{pmatrix} & 2\times2\\[9pt]
\texttt{P} & M & d\times d\\[3pt]
\texttt{H} & \begin{pmatrix}\mathrm{Re}\,M & -\mathrm{Im}\,M\\ \mathrm{Im}\,M & \mathrm{Re}\,M\end{pmatrix} & 2d\times2d\\[9pt]
\texttt{C} & \mathbf{1}+\begin{pmatrix}\mathrm{Re}\,S & \mathrm{Im}\,S\\ \mathrm{Im}\,S & -\mathrm{Re}\,S\end{pmatrix} & 2k\times2k
\end{array}
\end{equation*}
where for a disc $\tau$ is its radius and $z$ the complex number that it bounds: $(\tau,z)=(1,\,1+i\,f\cdot \alpha)$ for \texttt{U} and $(\eta,\,s_0+s\cdot \alpha)$ for \texttt{D}, while for \texttt{Q} they are $\tau_0+\tau\cdot \alpha$ and $z_0+z\cdot \alpha$.
The $2\times2$ matrix has determinant $\tau^2-|z|^2$ and trace $2\tau$, so it has no negative eigenvalue exactly when $\tau\ge|z|$; the matrix of \texttt{C} is that of \eqref{eq:coupled}.
From there on the solver treats all the records in the same way: each contributes its term $\log\det s_j$ to the barrier \eqref{eq:barrier} and its block to the matrix $A^{T}KA$ of \eqref{eq:newton}.

\subsection{Reading a file and running \texttt{scone}}\label{sec:reading}\label{sec:matrixfiles}\label{sec:outfolder}\label{sec:commandline}

Before any iteration \texttt{scone} simplifies the problem that it has read.
It eliminates the equalities, drops a record that contains no unknown and holds, and ends the run as infeasible when equalities contradict each other or a record without unknowns fails.
It also recognizes two opposite inequalities, $c+p\cdot \alpha\ge0$ and $-(c+p\cdot \alpha)\ge0$, as the equality that they state: this is how the input of SDPB writes an equality.
This matters, because no point lies strictly inside both inequalities, and an interior-point method needs a point strictly inside every constraint~\cite{Reehorst:2026xnt}; such equalities are best solved before the solver is called~\cite{Chiang:2026ubv}.

With \opt{pmp} in place of \opt{cone}, \texttt{scone} reads the JSON file that SDPB's converter \texttt{pmp2sdp} takes.
Its matrices, the \emph{blocks}, must be constant: in the present version a file with a block polynomial in $x$ is refused.
A sampled disc is there the $2\times2$ matrix~\eqref{eq:twobytwo} of Section~\ref{sec:formulation}, and an equality is two blocks of size one, opposite digit for digit, which \texttt{scone} reads as the equality.

With \opt{outDir} it also writes the output folder of SDPB.
Three files are always written: \texttt{out.txt} holds SDPB's seven lines, \texttt{c\_minus\_By} every block of the file evaluated at the solution, and \texttt{iterations.json} those of SDPB's keys for which \texttt{scone} has a number.
The two solvers agree on the bound to within the gap, but less closely on the solution $\alpha$ itself.
The reason is that the objective fixes $\alpha$ to the gap along one direction only; along the others the solution follows the boundary of the allowed region, and it is determined only to about the square root of the gap.
SDPB iterates until its residuals are far below the gap, which brings its solution closer to the optimum, whereas \texttt{scone} stops as soon as the bound is certified.
This does not affect the bound; a script that uses the digits of $\alpha$, for instance to reconstruct the amplitude, should ask for a smaller gap.
The multipliers that are written, in both solvers, depend on where the run stops, and they are useful only to see which constraints are saturated.

The main options, with their default values, are
\begin{center}
\small
\begin{tabular}{@{}lll@{}}
\toprule
option & meaning & default \\
\midrule
\opt{cone} \textit{file} & input: a cone file & \\
\opt{pmp} \textit{file} & input: a matrix file of SDPB & \\
\opt{gap} \textit{x} & accuracy asked: the relative width of the bracket & $10^{-12}$ \\
\opt{prec} \textit{bits} & precision of the data and of the checks & 768 \\
\opt{work} \textit{list} & arithmetic of the iterations, in the order of use & \texttt{dd,mp192/dd} \\
\opt{threads} \textit{n} & number of threads & all cores \\
\opt{out} \textit{folder} & output folder & \\
\opt{outDir} \textit{folder} & output folder, in SDPB's layout & \\
\bottomrule
\end{tabular}
\end{center}
and \texttt{scone} without arguments prints them all.
The default of \opt{work} is the sequence of Section~\ref{sec:ladder}: double-double first (\texttt{dd}), and then 192 bits, with the factorizations still in double-double (\texttt{mp192/dd}), only if double-double runs out.
The exit status is 0 for `optimal, certified', 1 for any other failure, 2 for a bad command line, 3 for a file shown to be infeasible, and 5 for an output file that cannot be written.

\subsection{From SDPB to \texttt{scone}}\label{sec:sdpb}

For a user who runs SDPB~\cite{Simmons-Duffin:2015qma,Landry:2019qug} today, only one command changes: \texttt{scone} reads the file that SDPB reads and writes the folder that SDPB writes, so that a program that writes SDPB's input can stay as it is.
The two calls of a script,
\begin{quote}
\small\ttfamily\raggedright
pmp2sdp -{}-precision=448 -{}-input=pmp.json -{}-output=sdp\\
sdpb -s sdp -{}-precision=448 -{}-dualityGapThreshold=1e-15\\
\hspace*{2.5em}-{}-outDir out -{}-writeSolution y,z
\end{quote}
become
\begin{quote}
\small\ttfamily\raggedright
scone -{}-pmp pmp.json -{}-gap 1e-15 -{}-outDir out -{}-writeSolution y,z
\end{quote}
Here \texttt{-{}-gap} is SDPB's \texttt{dualityGapThreshold}, and there is no precision to set: \texttt{scone} chooses that of each stage itself.
The input is the matrix file of Section~\ref{sec:formulation}, in the JSON form that \texttt{pmp2sdp} takes, and the output folder has SDPB's files, as described above.

A script has three things to watch.
The matrices of the file must not depend on SDPB's continuous variable $x$, which is the case for constraints imposed at sample points; any other file is refused.
The tolerance must be stated, since the defaults differ: $10^{-30}$ for SDPB and $10^{-12}$ for \texttt{scone}.
And the script must accept exit status~1, which \texttt{scone} returns when a problem is not solved.

Reading SDPB's file has a price.
From SDPB's files \texttt{scone} certifies all 24 problems of Table~\ref{tab:families}, but it takes 1.5 to 6.0 times as long as from its own cone files, which are smaller and faster to read.
These factors compare version~0.1.1 on SDPB's files with version~0.1.0, the version of Table~\ref{tab:families}, on the cone files.
The factor is largest on the pions, the two particles and supergravity, where the change of variables keeps its fast route on the cone file but not on SDPB's file: there \texttt{scone} falls back on the slower Gram--Schmidt procedure (Appendix~\ref{sec:covdetails}).
Except for supergravity, the times of Table~\ref{tab:families} are those from cone files: a program that writes the cone file directly, one record for each constraint, gets them (Appendix~\ref{sec:format}).

We verified the output folder against SDPB's, file by file.
The whole workflow of an ongoing project was also run with \texttt{scone} in place of SDPB, by Kelian H\"aring.

\section{The certificate}\label{sec:certificate}

In this appendix we give the details of Section~\ref{sec:stop}: we derive the two-sided bound \eqref{eq:bracket} on the optimum, we prove the inequality \eqref{eq:certificate} of the certificate, and we describe how \texttt{scone} evaluates it.

\subsection{The bound on the optimum, and how a stopping test fails}\label{sec:stopfail}

We first derive the bound \eqref{eq:bracket} of Section~\ref{sec:ipm} on the optimum $\alpha_*$,
\begin{equation}
b\cdot \alpha\;\le\;b\cdot \alpha_*\;\le\;b\cdot \alpha+x\cdot s\,,
\label{eq:bracket-again}
\end{equation}
and then discuss how a stopping test based on it can fail.

Let $\alpha$ and $\alpha'$ be two allowed points, with slacks $s$ and $s'$, and let $x$ be multipliers with no negative eigenvalues.
We do not assume that the multipliers satisfy their equation $A^{T}x+b=0$, and we call $r=A^{T}x+b$ the amount by which they miss it: it vanishes on the central path, but not in a numerical computation.
Using $s'-s=A\,(\alpha'-\alpha)$ we have
\begin{equation}
b\cdot (\alpha'-\alpha)\;=\;r\cdot(\alpha'-\alpha)-x\cdot A\,(\alpha'-\alpha)\;=\;x\cdot s\;-\;x\cdot s'\;+\;r\cdot(\alpha'-\alpha)\;\le\;x\cdot s\;+\;r\cdot(\alpha'-\alpha)\,.
\label{eq:gap}
\end{equation}
In the last step we dropped the term $-\,x\cdot s'$, which is never positive: $x\cdot s'=\sum_j\mathrm{tr}\,x_j\,s'_j$ is a sum of traces of products of two symmetric matrices with no negative eigenvalues, and the product of two positive semidefinite matrices has a non-negative trace.\footnote{For a linear inequality it is simply the product of two non-negative numbers.}
The inequality \eqref{eq:gap} holds for any two allowed points $\alpha$ and $\alpha'$, and for any multipliers $x$ with no negative eigenvalues.
We now take $\alpha'=\alpha_*$, the optimum.
On the central path $r=0$, and \eqref{eq:gap} becomes $b\cdot \alpha_*\le b\cdot \alpha+x\cdot s$, the upper bound in \eqref{eq:bracket-again}; the lower one, $b\cdot \alpha\le b\cdot \alpha_*$, holds simply because $\alpha$ is allowed, and therefore cannot do better than the optimum.
We kept $r$ in \eqref{eq:gap} because in a numerical computation it does not vanish, due to rounding errors: the bound then has the extra term $r\cdot(\alpha'-\alpha)$, and while the solver knows $x\cdot s$, it does not know the distance $|\alpha'-\alpha|$ that multiplies $r$~\cite{JanssonChaykinKeil2007}.

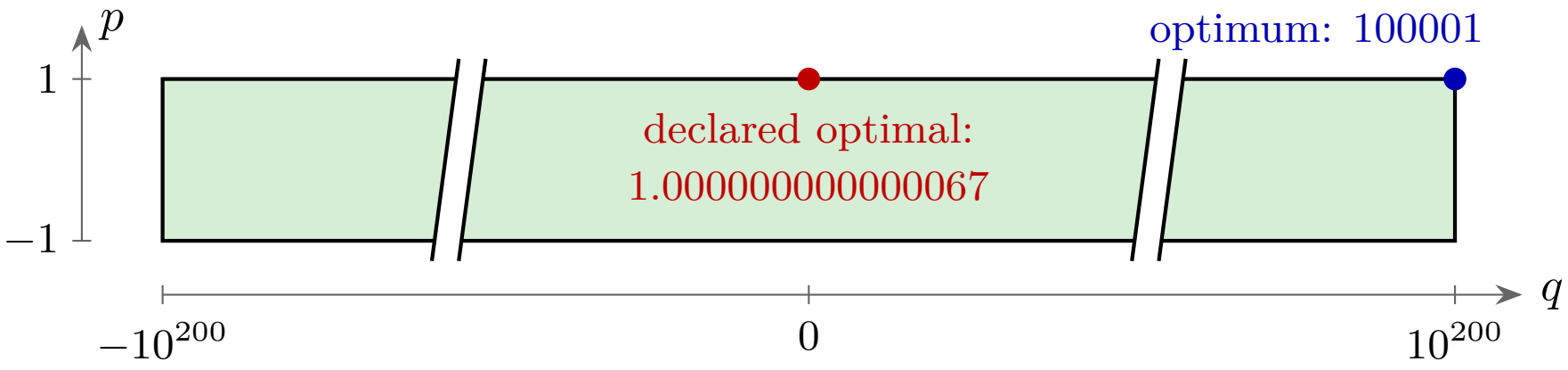
\begin{figure}[t!]
\centering
\begin{tikzpicture}[x=1cm,y=1cm,>={Stealth[length=2mm]},font=\small]
  \colorlet{sconeset}{green!55!black!16}
  \colorlet{sconebad}{red!75!black}
  \colorlet{sconegood}{blue!70!black}
  \fill[sconeset] (0.6,-0.6) rectangle (10.2,0.6);
  \draw[thick] (0.6,-0.6) rectangle (10.2,0.6);
  \foreach \x in {2.6,7.8} {
    \fill[white] (\x,-0.75) -- (\x+0.2,0.75) -- (\x+0.4,0.75) -- (\x+0.2,-0.75) -- cycle;
    \draw[thick] (\x,-0.75) -- (\x+0.2,0.75);
    \draw[thick] (\x+0.2,-0.75) -- (\x+0.4,0.75);
  }
  \draw[->,black!60] (0.0,-0.6) -- (0.0,1.0) node[right,black] {$p$};
  \draw[black!60] (-0.07,0.6) -- (0.07,0.6) node[left=3pt,black,font=\footnotesize] {$1$};
  \draw[black!60] (-0.07,-0.6) -- (0.07,-0.6) node[left=3pt,black,font=\footnotesize] {$-1$};
  \draw[->,black!60] (0.6,-1.0) -- (10.7,-1.0) node[right,black] {$q$};
  \foreach \x/\lab in {0.6/{$-10^{200}$},5.4/{$0$},10.2/{$10^{200}$}} {
    \draw[black!60] (\x,-0.93) -- (\x,-1.07);
    \node[below,font=\footnotesize] at (\x,-1.07) {\lab};
  }
  \fill[sconebad] (5.4,0.6) circle (2.4pt);
  \node[sconebad,anchor=north,font=\footnotesize,align=center] at (5.4,0.48) {declared optimal:\\$1.000000000000067$};
  \fill[sconegood] (10.2,0.6) circle (2.4pt);
  \node[sconegood,anchor=south east,font=\footnotesize] at (10.55,0.68) {optimum: $100001$};
\end{tikzpicture}
\caption{A stopping test that fails. The objective $p+10^{-195}\,q$ is maximized on the green rectangle, $|p|\le1$ and $|q|\le10^{200}$ (not to scale). At the red point the quantities that a solver can evaluate are tiny, but the optimum (blue) is far away, in a direction along which the objective grows very slowly.}
\label{fig:stop}
\end{figure}

As a consequence, a stopping test can fail in two ways.
If it requires every constraint to hold up to a threshold in absolute units, it can accept a violated constraint that is written at a small scale: for instance, $10^{-50}\,(1-\alpha)\ge0$ is violated at $\alpha=1+10^{-10}$ by only $10^{-60}$ (Appendix~\ref{sec:valthresholds} has a measured case).
If instead it assumes or estimates the distance $|\alpha'-\alpha|$ that multiplies $r$ in \eqref{eq:gap}, it can stop too early when the allowed region is long and thin, or unbounded in a direction along which the objective keeps growing.
Figure~\ref{fig:stop} shows an example: on a rectangle of sides 2 and $2\times10^{200}$ the objective $p+10^{-195}\,q$ has its maximum, $100001$, at the far end, but at the point marked in red both $x\cdot s$ and $r$ are tiny, and a test that takes the distance to be of order one declares it optimal.

The final check of Section~\ref{sec:stop} excludes the first possibility: it evaluates every constraint of the input file at the point returned, in high precision, and requires each to hold by more than the rounding error of the evaluation, with no threshold. The certificate \eqref{eq:certificate} excludes the second, since it bounds the objective at every allowed point without any assumption on the distance.

\subsection{Statement and proof}\label{sec:certproof}

In this section we state precisely the inequality \eqref{eq:certificate} of the certificate, and we prove it.

We write the cone problem \eqref{eq:problem} in the form: maximize $b\cdot \alpha$ over the \emph{allowed} $\alpha\in\mathbb{R}^n$, namely those for which no matrix of the list $s=c+A\,\alpha$ has a negative eigenvalue.
Here $s$ is the list of the slacks $s_j$, one real symmetric matrix for each constraint, as given in Appendix~\ref{sec:conefile}.
For two lists, $x\cdot s=\sum_j\mathrm{tr}\,x_j\,s_j$, and $\|s\|^2=s\cdot s$ is the sum of the squares of all entries.

\paragraph{Statement.}
Let $\alpha$ be allowed, with slacks $s$.
Let $\bar x$ be a list of positive-definite matrices, one for each constraint, all with eigenvalues at least $\lambda>0$, and let $\bar r=A^{T}\bar x+b$, the residual $r$ of \eqref{eq:gap} for these multipliers.
Let $\sigma>0$ be such that $\|A\,u\|\ge\sigma\,|u|$ for every vector $u$, and define $\eta=|\bar r|/(\sigma\lambda)$.
Then every allowed $\alpha'$, with slacks $s'$, satisfies
\begin{equation}
b\cdot \alpha'-b\cdot \alpha\;\le\;(1+\eta)\;\bar x\cdot s\;-\;(1-\eta)\;\bar x\cdot s'\,.
\label{eq:certfull}
\end{equation}
Since $\bar x\cdot s'\ge0$, for $\eta\le1$ the last term can be dropped, and we obtain \eqref{eq:certificate},
\begin{equation}
b\cdot \alpha'\;\le\;b\cdot \alpha+(1+\eta)\,\bar x\cdot s\qquad\text{for every allowed }\alpha'\,.
\end{equation}

\paragraph{Proof.}
Since $s'-s=A\,(\alpha'-\alpha)$, the definition of $\bar r$ gives the identity
\begin{equation}
b\cdot (\alpha'-\alpha)\;=\;\bar r\cdot(\alpha'-\alpha)+\bar x\cdot s-\bar x\cdot s'\,,
\label{eq:certidentity}
\end{equation}
which is \eqref{eq:gap} before its last step.
We need to bound the first term on the right without knowing $\alpha'-\alpha$.
By the Cauchy--Schwarz inequality and the definition of $\sigma$,
\begin{equation}
\bar r\cdot(\alpha'-\alpha)\;\le\;|\bar r|\,|\alpha'-\alpha|\;\le\;\frac{|\bar r|}{\sigma}\,\|s'-s\|\,,
\label{eq:certlower}
\end{equation}
so that it is enough to bound $\|s'-s\|$.
We do it constraint by constraint.
Since all the eigenvalues of $\bar x_j$ are at least $\lambda$,
\begin{equation}
\lambda\,\|s'_j-s_j\|\;\le\;\big\|\bar x_j^{1/2}\,(s'_j-s_j)\,\bar x_j^{1/2}\big\|\;\le\;\mathrm{tr}\,\bar x_j\,s'_j+\mathrm{tr}\,\bar x_j\,s_j\,.
\label{eq:certupper}
\end{equation}
The second step uses that $\bar x_j^{1/2}s'_j\,\bar x_j^{1/2}$ and $\bar x_j^{1/2}s_j\,\bar x_j^{1/2}$ are positive semidefinite, because both points are allowed: for two positive semidefinite matrices the norm of the difference is at most the sum of the traces, since the trace of their product is non-negative and the norm of each is at most its trace.
Summing over the constraints, and using that a sum of squares of non-negative numbers is at most the square of their sum, we find $\lambda\,\|s'-s\|\le\bar x\cdot s+\bar x\cdot s'$.
With \eqref{eq:certlower} this is $\bar r\cdot(\alpha'-\alpha)\le\eta\,(\bar x\cdot s+\bar x\cdot s')$, and with \eqref{eq:certidentity} we obtain \eqref{eq:certfull}.

The bound is elementary, and it is close in spirit to the rigorous error bounds of~\cite{Jansson2004,JanssonChaykinKeil2007,HaerterJanssonLange2012}.

\subsection{The certificate in practice}\label{sec:certcode}\label{sec:certlimits}

To use \eqref{eq:certificate} the solver needs multipliers $\bar x$ with $\eta=|\bar r|/(\sigma\lambda)\le1$: their residual $\bar r$ must be small compared with their smallest eigenvalue $\lambda$.
The multipliers of the last iteration do not satisfy this condition.
On the central path $x_j=\mu\,s_j^{-1}$, so a constraint that is far from saturated, with a slack of order one, has a multiplier of order $\mu$, which is tiny at the end of a run.
The smallest eigenvalue $\lambda$ is then tiny as well, while the residual $r=A^{T}x+b$ of these multipliers, which comes from rounding, is not smaller: their ratio $\eta$ can be large.

When this happens \texttt{scone} corrects the multipliers before using them.
We look for new multipliers $\bar x=x+\delta x$ that satisfy their equation, $A^{T}\bar x+b=0$, that is
\begin{equation}
A^{T}\delta x\;=\;-r\,.
\label{eq:correction-condition}
\end{equation}
These are $n$ equations, and they leave a large freedom in $\delta x$.
We use it to keep the multipliers positive definite, by taking a correction of the form
\begin{equation}
\delta x_j\;=\;-\,x_j\,(A\,v)_j\,x_j\,,\qquad\text{so that}\qquad \bar x_j\;=\;x_j^{1/2}\,\Big(\mathbf{1}-x_j^{1/2}\,(A\,v)_j\,x_j^{1/2}\Big)\,x_j^{1/2}\,,
\label{eq:correction}
\end{equation}
with $v$ a vector of $n$ numbers: a correction of this form is small where the multiplier is small, and $\bar x_j$ stays positive definite as long as $v$ is small.
It is also the change of $\mu\,s_j^{-1}$ when the slacks are moved by $\mu\,A\,v$, the same kind of change that a Newton step makes.
Putting \eqref{eq:correction} into \eqref{eq:correction-condition} fixes $v$: it solves $n$ linear equations,
\begin{equation}
\big(A^{T}K\,A\big)\,v\;=\;r\,,
\end{equation}
where $K$ now acts on the block of constraint $j$ as $u\mapsto x_j\,u\,x_j$, a system of the same form as \eqref{eq:newton}.
The solver then evaluates the four quantities that enter \eqref{eq:certificate}, namely $\bar r$, $\lambda$, $\sigma$ and $\bar x\cdot s$, at 768 bits, each with a bound on its rounding error, and it declares the problem solved if $\eta\le\tfrac12$ and the bound is within the gap.

Not every step of this evaluation carries a rigorous bound on its rounding error.
In three places we rely on a standard estimate instead:
when the change of variables is computed by Gram--Schmidt, where we use the usual first-order estimate of the error of an orthogonalization;
for the lower bound $\sigma$, when it is obtained from a factorization made in the arithmetic of the iterations;
and for the unknowns eliminated through the equalities of the input file, which are recomputed for the $\alpha$ written in the output without tracking their rounding.
We know of no problem in which one of these makes a certified bound wrong, and the factor of two between the limit $\eta\le\tfrac12$ used by the code and the condition $\eta\le1$ of \eqref{eq:certificate} leaves some margin, although not a proven one.

Finally, for some problems no certificate exists.
This happens when the allowed region is unbounded in a direction along which the objective does not decrease, when the optimum is approached but not attained, or when the multipliers that would certify it are too small for the working precision.
In these cases there are no multipliers, or almost none, that satisfy $A^{T}x+b=0$ with all their eigenvalues strictly positive, a situation that is common in bootstrap problems~\cite{Reehorst:2026xnt}.
The run then ends as not solved; the point that it returns is still allowed, so its objective is a valid lower bound on the optimum.

\section{Details of the algorithm}\label{sec:algdetails}

This appendix completes Section~\ref{sec:algorithm} for the reader who wants to write such a solver.
It explains how the factorization \eqref{eq:QR} is computed, derives the Newton step \eqref{eq:newton}, and describes what the solver does when double-double is not enough.

\subsection{Computing the change of variables}\label{sec:covdetails}

We need the triangular matrix $R$ of $A=Q\,R$, to more digits than the cancellation takes.
The textbook way is the Gram--Schmidt procedure in multiple precision, by default at 768 bits.
For $m$ rows and $n$ unknowns it costs $m\,n^2$ multiplications of such numbers, and it would dominate the run.

\texttt{scone} has a faster route.
Read at 768 bits, every number of the file is an integer times a power of two: for instance $0.75=3\times2^{-2}$, and a number such as $0.1$, which has no finite binary expansion, is rounded once to the nearest number $k\times2^{-e}$ with $k$ an integer of 768 bits.
Taking the powers of two out, the matrices to multiply are matrices of integers.
These integers are long, hundreds of digits each, and multiplying them one by one is slow.
The product can instead be computed exactly from short numbers only, with the following idea~\cite{Johansson2019,flint,DumasGiorgiPernet2008}.

Fix a prime $p$, and keep of every integer only its remainder after division by $p$.
The remainder of a sum or of a product is found from the remainders of its terms, so the product of two matrices can be computed with remainders alone.
\texttt{scone} takes primes just below $2^{24}$: the remainders are then small enough for every number met in the product to be an integer below $2^{53}$, which a machine number holds exactly. Modulo one prime the product is therefore an ordinary matrix product in machine arithmetic, the fastest operation that a processor has, and it is exact.
It gives the remainders of the entries of the product, not the entries themselves.
But the remainders with respect to several primes together determine an integer: the \emph{Chinese remainder theorem} states that an integer smaller than the product $p_1p_2\cdots p_k$ of distinct primes is fixed uniquely by its $k$ remainders, and gives a formula to reconstruct it.
For example, take the primes 5 and 7 and compute $3\times4$.
The remainders of the product are
\begin{equation}
3\times4\;=\;12\;\to\;2\quad(\text{division by }5)\,,\qquad 3\times4\;=\;12\;\to\;5\quad(\text{division by }7)\,,
\end{equation}
and among the integers from 0 to 34 only 12 has remainder 2 when divided by 5 and remainder 5 when divided by 7.
\texttt{scone} does the same with a few dozen primes, enough for their product to exceed every entry of the result: one machine matrix product for each prime, and then the reconstruction of each entry.
Nothing is rounded at any point.
SDPB multiplies matrices in the same way since its version~3.0~\cite{Chang:2024whx}.
With such products the solver finds a triangular matrix $T$ close to $R^{-1}$, in two steps.
It first takes $2n+64$ random combinations of the rows of $A$ and orthogonalizes those, a much smaller matrix than $A$, which gives a first approximation of $R^{-1}$; the random numbers come from a fixed seed, so that every run does the same.
It then corrects this approximation once against the rows of $A$ themselves.
Finally it sets
\begin{equation}
Q\;=\;A\,T\,,\qquad T\simeq R^{-1}\,.
\end{equation}
Since $T$ is only close to $R^{-1}$, the columns of $Q$ are only nearly orthonormal; the solver checks how nearly before it uses them, and if the check fails it falls back on Gram--Schmidt.
This is sufficient for our purpose, which is to remove the cancellations and not to orthogonalize exactly.

It is no longer sufficient when one constraint is written at a scale far from the others.
For this reason the solver compares, in the new unknowns, the size of the constant of each constraint with that of its row.
While these sizes lie within $2^{40}\simeq10^{12}$ of each other it keeps the fast route.
Beyond, it measures how far the columns of $Q$ are from orthonormal, and keeps the fast route as long as this allows, if need be after computing $T$ again with more digits; otherwise it repeats the change of variables by Gram--Schmidt.
Both the 768 bits and the limit $2^{40}$ are choices of ours, not derived.

\subsection{The Newton step}\label{sec:newtondetails}

Here we derive the system \eqref{eq:newton} of a Newton step, first in the simplest case and then in general.

The step looks for changes $\Delta \alpha$, $\Delta s$ and $\Delta x$ such that the three conditions \eqref{eq:path},
\begin{equation*}
s\;=\;c+A\,\alpha\,,\qquad A^{T}x+b\;=\;0\,,\qquad x_j\,s_j\;=\;\mu\,\mathbf{1}\,,
\end{equation*}
hold at $(\alpha+\Delta \alpha,\,s+\Delta s,\,x+\Delta x)$, where $\mu$ is the new, lowered value.
In the simplest case the current point has $s=c+A\,\alpha$ exactly.
The first two conditions are linear already.
The third is not: we write it as $x_j=\mu\,s_j^{-1}$ and expand the inverse to first order in $\Delta s_j$.
This gives
\begin{equation}
\Delta s\;=\;A\,\Delta \alpha\,,\qquad A^{T}(x+\Delta x)+b\;=\;0\,,\qquad x_j+\Delta x_j\;=\;\mu\,s_j^{-1}-\mu\,s_j^{-1}\,\Delta s_j\,s_j^{-1}\,.
\label{eq:linearized}
\end{equation}
Putting the third and then the first into the second, component $k$ of the second condition reads
\begin{equation}
b_k+\mu\sum_j\mathrm{tr}\big(A_{j,k}\,s_j^{-1}\big)-\mu\sum_j\mathrm{tr}\Big(A_{j,k}\,s_j^{-1}\,\Big(\sum_{l=1}^{n}A_{j,l}\,\Delta \alpha_l\Big)\,s_j^{-1}\Big)\;=\;0\,,
\end{equation}
where we used that $(A^{T}x)_k=\sum_j\mathrm{tr}\,(A_{j,k}\,x_j)$ and that $\Delta s_j=\sum_l A_{j,l}\,\Delta \alpha_l$.
This is one linear system for the $n$ components of $\Delta \alpha$,
\begin{equation}
\sum_{l=1}^{n}H_{kl}\,\Delta \alpha_l\;=\;b_k+\mu\sum_j\mathrm{tr}\big(s_j^{-1}A_{j,k}\big)\,,\qquad
H_{kl}\;=\;\mu\sum_j\mathrm{tr}\big(A_{j,k}\,s_j^{-1}A_{j,l}\,s_j^{-1}\big)\,.
\label{eq:newton-path}
\end{equation}
These are $n$ linear equations for the $n$ unknowns $\Delta \alpha_l$.
Every constraint adds one term to each sum, and its small matrices enter only there.
When the slacks are numbers the $A_{j,k}$ are numbers too, the entries of the constraint matrix $A$, and
\begin{equation}
H_{kl}\;=\;\sum_j A_{j,k}\,\frac{\mu}{s_j^{2}}\,A_{j,l}\,,\qquad\text{that is}\qquad H\;=\;A^{T}K\,A\,,\quad K=\mathrm{diag}\big(\mu/s_j^{2}\big)\,,
\label{eq:AKA-path}
\end{equation}
an ordinary product of three matrices.
In general it is the same product, with $K$ no longer diagonal but made of one small square block for each constraint, acting on the entries of its slack.
Once $\Delta \alpha$ is known, \eqref{eq:linearized} gives $\Delta s$ and $\Delta x$.

The right-hand side of \eqref{eq:newton-path} is the gradient \eqref{eq:gradient} of $\mathcal{O}_\mu$ at the current point, and $-H$ is the matrix of its second derivatives: the step is Newton's method for the maximum of $\mathcal{O}_\mu$.
This is \eqref{eq:newton}, with $g$ the right-hand side of \eqref{eq:newton-path}.

The derivation above assumed a point that satisfies $s=c+A\,\alpha$, and it replaced the multipliers by $\mu\,s_j^{-1}$.
A point of an actual run satisfies neither exactly.
It misses the first two conditions of \eqref{eq:path} by
\begin{equation}
\rho\;=\;c+A\,\alpha-s\,,\qquad r\;=\;A^{T}x+b\,,
\end{equation}
and its multipliers $x_j$ are variables of their own.
Asking that the conditions hold after the step, to first order, gives
\begin{equation}
\Delta s\;=\;A\,\Delta \alpha+\rho\,,\qquad A^{T}\Delta x\;=\;-r\,,\qquad \Delta x_j\;=\;\mu\,s_j^{-1}-x_j-P_j\,\Delta s_j\,P_j\,.
\label{eq:newton-lin}
\end{equation}
The third equation is the linearization of $x_j\,s_j=\mu\,\mathbf{1}$ in the symmetric form of Nesterov and Todd~\cite{NesterovTodd1997,NesterovTodd1998}: $P_j$ is the positive-definite matrix that solves $P_j\,s_j\,P_j=x_j$.
On the central path $P_j=\sqrt{\mu}\,s_j^{-1}$, and the equation is the third of \eqref{eq:linearized}; for a slack that is a number, $P_j^2=x_j/s_j$.
Putting the third and the first into the second leaves
\begin{equation}
\big(A^{T}K\,A\big)\,\Delta \alpha\;=\;r+A^{T}\big(\mu\,s^{-1}-x\big)-A^{T}K\,\rho\,,
\label{eq:schur}
\end{equation}
where $K$ acts on the block of constraint $j$ as $u\mapsto P_j\,u\,P_j$ and $s^{-1}$ collects the $s_j^{-1}$.
For $\rho=0$ and $x_j=\mu\,s_j^{-1}$ this is \eqref{eq:newton-path}.

Most of the work goes into the matrix of this system: the product $A^{T}KA$ takes $m\,n^2/2$ multiplications in double-double, and its Cholesky factorization $A^{T}KA=L\,L^{T}$, with $L$ triangular, $n^3/6$ more.
SDPB forms a product of the same kind at its working precision; it dominated the running time of the computations of~\cite{Simmons-Duffin:2015qma}.
How far $\mu$ is lowered at each step is set by Mehrotra's rule~\cite{Mehrotra1992}.

The centring of Section~\ref{sec:iteration} uses the same step with $\mu$ held fixed.
It starts from the $\alpha$ that makes the entries of $c+A\,\alpha$ smallest in the least-squares sense, with the slacks shifted to positive eigenvalues; this point need not be allowed.

\subsection{When double-double runs out}\label{sec:ladderdetails}\label{sec:certcost}

As $\mu$ decreases the eigenvalues of $A^{T}KA$ spread over more and more digits, and the solution of \eqref{eq:schur} loses them.
The solver monitors the diagonal of $L$: when it spreads over more than $2^{32}$ the solver no longer forms the product: it takes $L$ from an orthogonalization of the columns of $K^{1/2}A$, which spread over half as many digits.
The limit is a choice of ours, and it is read without first scaling the matrix, which makes it cautious (Section~\ref{sec:gain}).

If the residual $r$ still stops decreasing, the solver raises the precision, as described in Section~\ref{sec:ladder}.
At the first level it carries the point $(\alpha,s,x)$ and every product of $A$ with a vector at 192 bits~\cite{FousseEtAl2007}, and still computes $L$ in double-double.
It then solves \eqref{eq:schur} by conjugate gradients, which need only the action $v\mapsto A^{T}(K(A\,v))$ of the matrix, with the double-double factor as approximate inverse.
This is iterative refinement in mixed precision~\cite{CarsonHigham2017,CarsonHigham2018}; raising the precision during a solve was proposed for SDPB in~\cite{Landry:2019qug}.

The certificate itself is cheap: for the single scalar at $N=20$ it takes 1.68\,s of the 26.5\,s of a run.

\section{Validation}\label{sec:valdetails}\label{sec:validation}

With too few digits a solver can stop at a value that looks converged and is wrong~\cite{WakiNakataMuramatsu2012,LasserreMagron2019,Kocvara2026}.
A run of \texttt{scone} that ends `optimal, certified' states two things: that its point $\alpha$ is allowed, and that no allowed point has an objective above the bound of \eqref{eq:certificate}, $b\cdot \alpha+(1+\eta)\,\bar x\cdot s$.
We tested both statements in two ways: against SDPB on the problems of this paper (Tables~\ref{tab:agreement} and~\ref{tab:agreement-families}), and on small problems whose answer is known exactly, some of them built to defeat a stopping test.

\subsection{Agreement with SDPB}\label{sec:valagreement}

We take the single scalar, whose cancellations are the deepest, at its seven truncation orders, and ask both solvers for a gap of $10^{-12}$.
Table~\ref{tab:agreement} gives the interval in which each locates the optimum: the two overlap at every order.

\begin{table}[t!]
\centering
\footnotesize

\begin{tabular}{@{}rrr@{\quad\ }cr@{\quad\ }cr@{}}
\toprule & & & \multicolumn{2}{c}{SDPB} & \multicolumn{2}{c}{\texttt{scone}} \\
\cmidrule(lr){4-5}\cmidrule(l){6-7}
$N$ & unknowns & constraints & %
objective & width & objective & width \\
\midrule
8 & 131 & 5571 & $5.114\,286\,693\,175\,286$ & 8.0 & $5.114\,286\,693\,175\,405$ & 1.3 \\
10 & 205 & 4957 & $5.905\,437\,217\,319\,722$ & 5.9 & $5.905\,437\,217\,319\,781$ & 0.4 \\
12 & 295 & 5855 & $6.415\,355\,442\,917\,734$ & 5.6 & $6.415\,355\,442\,917\,200$ & 4.4 \\
14 & 401 & 6521 & $6.720\,167\,930\,271\,327$ & 9.7 & $6.720\,167\,930\,271\,578$ & 6.1 \\
16 & 523 & 7254 & $6.894\,043\,578\,224\,062$ & 7.8 & $6.894\,043\,578\,221\,567$ & 12.5 \\
18 & 661 & 7889 & $6.981\,895\,341\,077\,096$ & 5.6 & $6.981\,895\,341\,076\,330$ & 9.0 \\
20 & 815 & 8659 & $7.062\,646\,337\,348\,850$ & 8.6 & $7.062\,646\,337\,348\,867$ & 13.3 \\
\bottomrule
\end{tabular}

\smallskip
{\footnotesize\raggedright Objective: its value at the point returned. Width: the distance to the upper bound, in units of $10^{-12}$; the gap asked, $10^{-12}$, allows 10 to 14 units.\par}
\caption{Intervals in which SDPB and \texttt{scone} locate the optimum of the single-scalar problem, on the same constraints, at seven truncation orders $N$ of the ansatz.}
\label{tab:agreement}
\end{table}

A word of caution is in order.
Some coefficients of these constraints come from numerical integrals and are known only to a limited number of digits, and from $N=14$ on the optimum is sensitive to the digits beyond.
For the comparison to make sense the two solvers must read the same numbers, so the cone file repeats, digit by digit, the decimal numbers of SDPB's file.

For the other families, Table~\ref{tab:agreement-families} gives the largest distance of \texttt{scone}'s objective from its reference, which is SDPB's optimum on the same file or, for the dual bound, an interval computed by a third program, which shares no code with either solver.
In every run it is within the gap asked.

\begin{table}[t!]
\centering
\footnotesize
\setlength{\tabcolsep}{6pt}
\begin{tabular}{@{}lrrcc@{}}
\toprule
family & sizes & unknowns & gap & distance \\
\midrule
one massive scalar & 7 & 131--815 & $10^{-12}$ & $2.5\times 10^{-12}$ \\
dual bound & 4 & 61--240 & $10^{-13}$ & $6.0\times 10^{-12}$$^{\,\dagger}$ \\
massless pions & 7 & 129--434 & $10^{-15}$ & $5.5\times 10^{-16}$ \\
two particles, two dimensions & 4 & 158--1278 & $10^{-12}$ & $6.8\times 10^{-13}$ \\
supergravity files & 2 & 113, 277 & $10^{-12}$ & within the gap \\
\bottomrule
\end{tabular}

\smallskip
{\footnotesize\raggedright Distance: the largest distance of $b\cdot \alpha$ from the reference over the runs of a family; in every run it is within the gap. The reference is SDPB's optimum, except for the dual bound (see the text). $^{\dagger}$Including runs at a gap of $10^{-12}$.\par}
\caption{Agreement of \texttt{scone} with its reference on the same constraints, by family.}
\label{tab:agreement-families}
\end{table}

We also checked independently that the points returned are allowed.
A program that shares no code with the solver evaluates every constraint of a file at the point returned, in its original form and in \emph{ball arithmetic}~\cite{Johansson2017}, where every number carries a rigorous bound on its error.
On the single scalar and on the massless pions, at their seven sizes, it finds no constraint violated or undecided.

The comparison also showed one case in which the two solvers disagree, and it is instructive.\label{sec:valthresholds}
SDPB stops when its errors fall below thresholds in absolute units, $10^{-30}$ by default~\cite{Simmons-Duffin:2015qma}.
In one of the two supergravity files many constraints are smaller than that, and with the default thresholds SDPB reports an optimal solution at a point that violates two discs, with an objective wrong by more than the gap.
With lower thresholds, the known remedy~\cite{Ferretti:2026iij}, it reaches an optimum inside the interval of \texttt{scone}.
This is a property of absolute thresholds and not of a particular solver; the final check of \texttt{scone} has no such threshold, since it decides the sign of every inequality, however small.

\subsection{Problems with known answers}\label{sec:valexact}\label{sec:valhostile}

The \emph{test suite} of the released code has 1085 cases, on small problems whose optimum is known exactly and on files that must be refused.
A case passes when $b\cdot \alpha$ agrees with the exact optimum to $10^{-10}$ and the run ends `optimal, certified'; all of them pass.
As an illustration we show one of them, which imitates a partial wave of high spin close to threshold, where the amplitude is tiny: $S=1+i\,(10^{-170}\,\alpha_1+i\,10^{-340}\,\alpha_2)$, so that
\begin{equation}
|S|^2\;=\;1\;-\;10^{-340}\,\big(2\,\alpha_2-\alpha_1^2\big)\;+\;10^{-680}\,\alpha_2^2\,.
\label{eq:toy-threshold}
\end{equation}
Unitarity is $\alpha_1^2\le2\,\alpha_2$ up to a term 340 digits smaller, and the maximum of $\alpha_1-\alpha_2$ is $1/2$ to as many digits.
The whole constraint sits 340 digits below the constant $1$: a check that forms $1-|S|^2$ from rounded numbers loses it.

A second, larger set of problems was built to defeat a stopping test: their optimum is known exactly by construction, and they are generated at random or designed so that a solver is tempted to stop too early, or to misread the file.
Each bound that a run states is compared with the exact optimum in exact fractions.
Of about 360000 runs, about 160000 end with a certified interval, and in every one of them the interval contains the exact optimum; nearly all the others end as not solved, are refused or reach a time limit.
The same problems do defeat a weaker test: when the certificate is replaced by an estimate of the distance to the optimum, 208 results are wrong.
These tests do not prove the program correct, and their exact optima reach 129 unknowns only.

\providecommand{\href}[2]{#2}\begingroup\raggedright\endgroup

\end{document}